\documentclass[10pt,twocolumn,letterpaper]{article}

\usepackage{cvpr}              % To produce the CAMERA-READY version
\definecolor{cvprblue}{rgb}{0.21,0.49,0.74}
\usepackage[pagebackref,breaklinks,colorlinks,allcolors=cvprblue]{hyperref}

\usepackage{fontawesome5}
\usepackage{diagbox}
\usepackage[normalem]{ulem}
\usepackage{rotating}
\usepackage{threeparttable}
\usepackage{booktabs}
\usepackage{colortbl}
\usepackage{multirow}
\usepackage{graphicx}
\usepackage{amssymb}
\usepackage{caption}

\def\ie{\emph{i.e.}}
\def\eg{\emph{e.g.}}

\newcommand{\figref}[1]{Figure~\ref{#1}}
\newcommand{\tabref}[1]{Table~\ref{#1}}
\newcommand{\equref}[1]{Eqn.~\ref{#1}}

\newcommand{\secref}[1]{\S\ref{#1}}

\usepackage{amsthm}
\newtheorem{proposition}{Proposition}
\newtheorem{remark}{Remark}
\newtheorem{corollary}[proposition]{Corollary}
\usepackage{array}
\usepackage{tabularx}
\newcolumntype{Y}{>{\centering\arraybackslash}X}
\def\ourmodel{\textsc{AstroWM}}
\title{\ourmodel: Recursive World Modeling for Astronomical Transient Forecasting}

\author{Jingyi Liu$^{1}$ \quad Ge-Peng Ji$^{2}$\thanks{Corresponding author: Ge-Peng Ji (gepengai.ji@gmail.com)} \quad Yulian Wu$^{3}$ \quad Chong-Chong He$^{4}$ \\ Salman Khan$^{2}$ \quad Fahad Shahbaz Khan$^{2}$\quad Rao Muhammad Anwer$^{2}$ \\
\small $^{1}$ KAUST \hspace{6pt} $^{2}$ MBZUAI \hspace{6pt} $^3$ NUS \hspace{6pt} $^{4}$ Research School of Astronomy and Astrophysics, Australian National University 
\\ \small \texttt{Project page: \url{recursci.com/astrowm}}
}

\begin{document}

% \twocolumn[{%
% \renewcommand\twocolumn[1][]{#1}%
% \maketitle
\makeatletter
\g@addto@macro\@maketitle{%
\begin{center}
\centering
\captionsetup{type=figure}
\includegraphics[width=\textwidth]{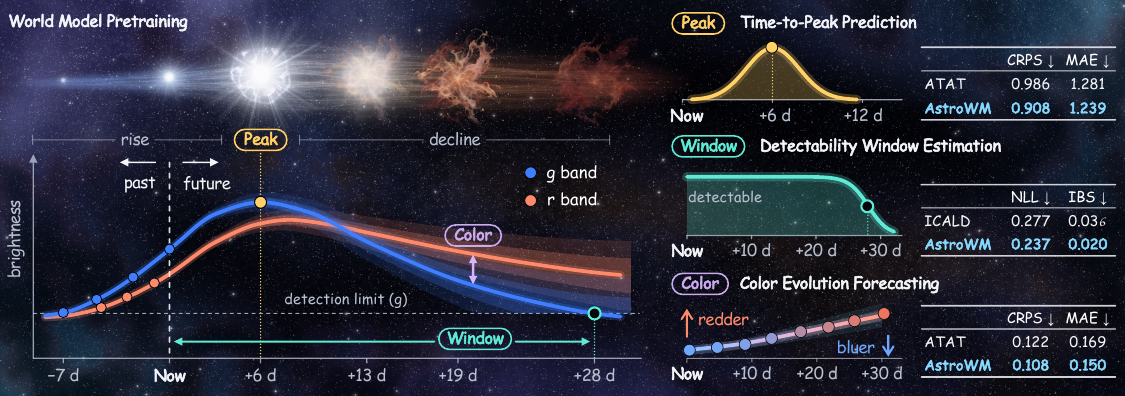}
\captionof{figure}{\textbf{Conceptual figure: one world model, diverse forecasts.} 
(1) Through astronomical world modeling, {\ourmodel} updates its latent dynamics as new observations arrive and forecast future states.
Task-specific readouts extend the pretrained world model for three forecasting tasks: (2) when a transient will peak, (3) how long it will remain detectable, and (4) how its color will evolve.}
% which forecasts the future of astronomical transients. By continually updating a latent state from incoming observations, it predicts \textbf{(1)} future brightness in any band at any time, and, with the same frozen model, \textbf{(2)} when a source will peak, \textbf{(3)} how long it remains detectable, and \textbf{(4)} how its color changes. 
% Tables compare {\ourmodel} with the strongest baseline (lower is better).
\label{fig:teaser}
\end{center}%
}

\makeatother

\maketitle
 
\begin{abstract}
% We introduce AstroWM, an astronomical world model that learns transient dynamics directly in latent space. We formulate it as a recursive update--predict loop conditioning in terms of elapsed time and observing configuration.
% They specify when and how the source is observed, respectively. 
% We maintain bounded memory to prevent storage from growing with the observation history. Memory reconfiguration combines short-term buffering with long-term consolidation to refine the predicted state for subsequent forecasts. 
% To learn consistent latent dynamics, we complement flux supervision with two self-consistency principles. Next-hop prediction aligns a forecast with the next observation-updated state. Multi-hop invariance encourages direct and composed forecasts to agree at the same future time. Both start from the same state without incorporating intermediate observations.
% 
% After pretraining, task-specific readouts reuse the frozen latent dynamics for three downstream tasks. We establish a long-horizon forecasting benchmark on Zwicky Transient Facility data, covering future-flux forecasting, time-to-peak prediction, detectability window estimation, and color evolution forecasting. In an evaluation involving 21 baselines across these four tasks, AstroWM outperforms the compared methods. Ablations show that self-consistency constraints improve predictive likelihood and reduce disagreement between direct and composed forecasts over horizons of up to 30 days.
We present \ourmodel, an astronomical world model for transient forecasting. We build a recursive update--predict loop conditioned on elapsed time (when to observe) and observing configuration (how to measure). To sustain this loop as the observation history grows, we continually reconfigure an updatable, bounded memory layer. This memory operates at two timescales: short-term buffering keeps recent contents, while long-term consolidation preserves a summary of the past. The reconfigured memory corrects the predicted state for subsequent forecasts. To explicitly regularize latent dynamics within this loop, we introduce two self-consistency principles: next-hop prediction aligns the predicted state with the next observation-updated state, while multi-hop invariance encourages direct and composed forecasts from the same initial state to agree at the same future time.
To evaluate transient forecasting, we establish a benchmark using data from the Zwicky Transient Facility. Across four benchmark tasks, {\ourmodel} achieves superior performance in comparisons involving 21 baselines. Further evaluation shows more stable and consistent latent evolution as the prediction interval increases. 
% Our code is publicly available at \url{www.recursci.com/astrowm}.
% Further evaluation 展示出我们的演化状态具备更佳的稳定性和一致性，随着时间跨度增加 
\end{abstract}    
\section{Introduction}\label{sec:intro}

% * 第1段 Background：大领域 → 子领域 → 当前任务 → 为什么重要
% https://www.nature.com/articles/nature25151
% 
% https://www.nature.com/articles/s41586-024-07116-6
% https://www.nature.com/articles/nature10990
% https://academic.oup.com/mnras/article/483/1/2/5162860
% 什么是transients?
Astronomical transients, such as supernovae and tidal disruption events, allow us to study astrophysical processes as they unfold \cite{bersten2018surge,gezari2012ultraviolet}. 
% transients有什么科学价值
Their evolving emission provides insights into stellar explosions \cite{zimmerman2024complex} and the disruption of stars by black holes \cite{gezari2012ultraviolet}. 
% 反复开展大范围巡天会有很大的资源压力
Monitoring these events requires wide-field time-domain surveys to repeatedly image large regions of the sky \cite{bellm2019zwicky}, while characterizing them through timely follow-up observations places additional demands on limited telescope resources \cite{ishida2019optimizing}.
Astronomers therefore need to anticipate when a transient will peak, how long it will remain detectable, and how its color will evolve. 

Recent advances in AI \cite{das2023decoder,ansari2024chronos} offer opportunities to learn from survey time series and forecast transient evolution from early observations \cite{charnock2017deep,muthukrishna2022real,johnson2026low}, helping prioritize and schedule follow-up \cite{sravan2020real}.
% 两个技术流派
Existing time-series models for transient forecasting broadly follow two paradigms.
%判别式模型根据观测历史对事件进行分类，通过类别标签监督隐式学习时间动态关系。这些标签通常需要光谱后续观测才能获得，因此数量稀缺。更重要的是，一个瞬变源从首次被探测到逐渐消退，可能始终具有相同标签，因此类别监督并未直接约束其状态如何演化。
First, discriminative models classify events from their histories, learning temporal dynamics implicitly through category-label supervision \cite{muthukrishna2019rapid,moller2020supernnova,cabrera2024atat}. 
These labels typically require spectroscopic follow-up with human involvement, and are therefore scarce \cite{villar2020superraenn}.
More importantly, a transient may carry the same label at different stages of its evolution, so category labels offer limited discriminability between evolutionary states.
% 生成式模型则重建或预测演化中的光变曲线，将监督施加在观测空间中解码后的测量值上。虽然这种方式提供了随时间变化的监督目标，但它将潜在状态演化与从状态到测量值的解码，耦合在同一个预测目标之下。
Second, generative models reconstruct or forecast evolving light curves, applying supervision to decoded measurements in observation space \cite{boone2021parsnip,muthukrishna2022real,wu2026seldon}.
While this supervision anchors predictions to time-varying targets, it couples state evolution and state decoding within a single prediction objective.
% 在这一目标下，潜在状态的偏差只有通过影响解码后的预测结果，才会受到惩罚。
Under this objective, latent-state discrepancies are penalized only through their effects on decoded predictions.
Intuitively, both paradigms learn ``what observations look like'', leaving latent dynamics only implicitly regularized.
% This motivates a question: can we develop a paradigm that learns transient evolution directly in latent space?

% Their supervision comes from category labels, which for real events require spectroscopic follow-up and are therefore scarce \cite{villar2020superraenn}, and which are, more importantly, largely static. For example, a transient may carry the same label from its first detection until it fades. The label therefore tells the model what the transient is, but little about its changing states.
% %
% \textbf{(b)} Generative models replace category labels with the measurements themselves to reconstruct or forecast evolving light curves \cite{boone2021parsnip,muthukrishna2022real,wu2026seldon}. Measurements are far more abundant and vary over time, so these models are naturally exposed to dynamics. However, predicting an observation couples two distinct processes under a single objective: how the state evolves, and how a state is decoded into a measurement. Thus, a prediction error alone may not reveal whether it stems from the evolution or from the decoding.

We instead study an observation-anchored paradigm for learning \textit{``how observations evolve''}, with explicit regularization of latent dynamics.
As shown in \figref{fig:teaser}, we introduce \ourmodel, an astronomical world model formulated as a \textbf{recursive update--predict loop}. This loop first predicts future states through latent dynamics, then updates memory with new observations to refine its state and continue forecasting.
Sustaining this loop as sparse, irregular observations accumulate presents three challenges below.
% : how to condition dynamics, how to manage memory, and how to learn reliable latent dynamics.

\noindent\textbf{(a)} The model must distinguish how a source evolves from how it is observed.
In the interactive environment of general world models \cite{ha2018worldmodels,hafner2019learning,hafner2020dreamer}, actions can alter an object's position, orientation, or motion. However, astronomy is primarily an observational science: transients themselves continue to evolve as time elapses, regardless of whether or how they are observed.
We therefore reformulate action conditioning in terms of elapsed time and observing configuration, specifying \textit{when and how} the source is measured, respectively.

\noindent\textbf{(b)} The loop should manage a growing observation history as the transient evolves.
We propose to maintain a shared, bounded memory throughout the loop, keeping its capacity fixed as new observations arrive.
We continually reconfigure this memory at two timescales.
\textit{Short-term buffering} retains recent observation records to support current-state updates.
\textit{Long-term consolidation} distills historical context into the memory under two policies: a writing policy controls how strongly each observation contributes, while a forgetting policy decides how quickly stored information decays.
Through \textbf{memory reconfiguration}, we refine the predicted state and use the updated state for subsequent forecasts, closing the recursive loop.

\noindent\textbf{(c)} Lastly, reliable forecasting within the closed loop depends on consistent latent dynamics. We introduce two complementary \textbf{self-consistency} principles to explicitly regularize latent evolution. First, we adopt \textit{next-hop prediction} to align the predicted state with the next observation-updated state. However, matching the next-hop state alone does not ensure that a direct forecast agrees with a sequence of shorter forecasts, even when both start from the same initial state and target the same future time.
We further propose \textit{multi-hop invariance} to encourage agreement between direct and composed predictions, without needing to acquire intermediate observations or human supervision.

In short, we present \textbf{\ourmodel}, an astronomical world model formulated as a recursive update--predict loop with latent regularization. Sustaining this loop relies on three key designs: (a) reformulating action conditioning in terms of elapsed time and observing configuration, (b) reconfiguring bounded memory at short-long timescales, and (c) regularizing latent dynamics through self-consistency principles.
Additionally, we establish an astronomical forecasting benchmark using survey data from the Zwicky Transient Facility \cite{bellm2019zwicky}. Results show that {\ourmodel} outperforms 21 competing models across four transient forecasting tasks, with ablations showing improved predictive likelihood and consistency over long horizons. 
\section{Related Work}

\begin{figure*}[t!]
\centering
\includegraphics[width=\linewidth]{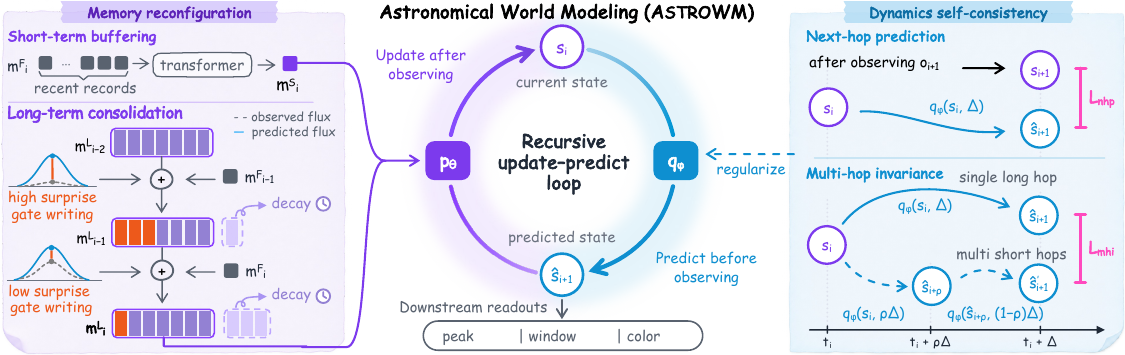}
\put(-287,5.9){\fontsize{7pt}{8pt}\selectfont \fontfamily{ppl}\selectfont~\secref{sec4:downstream_1}}
\put(-242,5.9){\fontsize{7pt}{8pt}\selectfont \fontfamily{ppl}\selectfont~\secref{sec4:downstream_2}}
\put(-205,5.9){\fontsize{7pt}{8pt}\selectfont \fontfamily{ppl}\selectfont~\secref{sec4:downstream_3}}
\caption{\textbf{Architecture of \ourmodel.} [Center panel] The recursive update--predict loop updates the latent state from new arriving astronomical observations and forecasts future evolution (\secref{sec:model_overview}). 
[Left panel] Memory reconfiguration under two timescales (\secref{sec:state_updates_memory}).
[Right panel] Dynamics regularization under two self-consistency principles (\secref{sec:state_dynamics}).
}\label{fig:astroWM}
\end{figure*}

% % % % % % % % % 
\noindent\textbf{AI for transient forecasting.}
% \DJI{build a taxonomy for diverse astro tasks using AI} 
% \DJI{we need an separate paragraph to discuss `temporal modeling' studies in astro}
% Existing AI applications in astronomy broadly center on three objectives: 
% % 
% \textit{(a) understanding astronomical observations}: Deep models have been widely used for source detection \cite{vafaei2019deepsource}, segmentation \cite{hausen2020morpheus}, strong-lens identification \cite{lanusse2018cmu}, galaxy morphology analysis \cite{walmsley2022practical}, alert filtering \cite{duev2019real}, foundation models \cite{parker2024astroclip,smith2024astropt,parker2026aion}, and vision-language understanding \cite{zaman2025astrollava};
% % 
% (b) \textit{connecting observations with underlying physical processes}: Simulation-based inference estimates latent source properties or cosmological parameters from observations \cite{thiele2026machine,duan2025neural,lemos2023robust}, while generative models learn astronomical data distributions for realistic image synthesis \cite{lanusse2021deep,fan2026category};
% % 
% (c) \textit{time-domain studies} further model how astronomical sources evolve, ranging from early transient recognition \cite{carrasco2019deep,muthukrishna2019rapid,shah2026leveraging} and anomaly detection \cite{muthukrishna2021real} to temporal representation learning \cite{zuo2026falco,li2025starembed} and continuous-time reconstruction under sparse, irregular observations \cite{fagin2024latent,oh2025modeling,chaini2026probabilistic}.
Existing work broadly spans three directions:
\textbf{(a)} Perceiving what is observed. 
Models address point-source detection and characterization \cite{vafaei2019deepsource}, galaxy morphology \cite{hausen2020morpheus,walmsley2022practical}, strong-lens identification \cite{lanusse2018cmu}, and real/bogus classification \cite{duev2019real}.
Beyond these, recent foundation models learn transferable representations from astronomical images \cite{smith2024astropt} and multimodal observations \cite{parker2024astroclip,parker2026aion1}, and vision-language model links images and language \cite{zaman2025astrollava}. 
% Generative models synthesize galaxy images
% further learn distributions of galaxy images to synthesize realistic samples 
% \cite{lanusse2021deep,fan2026category}.
%
\textbf{(b)} Explaining why it appears.
Simulation-based inference trains neural estimators on forward simulations
% to infer physical parameters from observations 
\cite{thiele2026machine} to infer source properties
% , ranging from the properties of individual sources in survey images 
\cite{duan2025neural} to cosmological parameters \cite{lemos2023robust}.
%
% \textbf{(c)} Modeling how it evolves.
% Classification spans recurrent models of partial light curves \cite{muthukrishna2019rapid} and image sequences \cite{carrasco2019deep}, continuous-time formulations \cite{oh2025modeling}, and multimodal fusion \cite{shah2026leveraging}.
% Label-free light-curve representations are learned through auto-encoding and generative modeling \cite{villar2020superraenn,boone2021parsnip}; transfer is explored via self-supervised pretraining \cite{zuo2026falco} and time-series foundation models \cite{li2025starembed}.
% \DJI{Explicit dynamics models use latent SDEs for quasar variability \cite{fagin2024latent} and, for transients, flux forecasting for anomaly detection \cite{muthukrishna2021real},
% latent neural ODEs for extrapolation \cite{wu2026seldon}, and neural processes for reconstruction and peak-time forecasting \cite{chaini2026probabilistic}.}
% In short, these models learn dynamics through flux reconstruction or prediction in observation space. 
% Our focus is on learning dynamics that agree with observations and remain consistent across different partitions of the same time interval.
\textbf{(c)} Modeling how it evolves. Classification spans recurrent models of partial light curves \cite{muthukrishna2019rapid} and image sequences \cite{carrasco2019deep}, continuous-time formulations \cite{oh2025modeling}, and multimodal fusion \cite{shah2026leveraging}. Label-free light-curve representations are learned through auto-encoding and generative modeling \cite{villar2020superraenn,boone2021parsnip}; transfer is explored via self-supervised pretraining \cite{zuo2026falco} and time-series foundation models \cite{li2025starembed}. Reconstruction and forecasting approaches further address quasar variability \cite{fagin2024latent}, transient anomaly detection through flux prediction \cite{muthukrishna2021real}, light-curve extrapolation \cite{wu2026seldon}, and reconstruction and peak-time forecasting \cite{chaini2026probabilistic}. 
% \sout{However, under an observation-space reconstruction or forecasting objective, state evolution and state decoding are optimized jointly: latent-state discrepancies are implicitly penalized through their effects on decoded space.}
Although some recurrent forecasting models \cite{wu2026seldon,rubanova2019latent,bilovs2021neural} update states at each observation, they do not maintain an independent memory layer to summarize the growing observation history. More importantly, their latent discrepancies are penalized only implicitly through their effects on decoded predictions.
\noindent\textbf{Scientific world models.}
% https://www.nvidia.com/en-us/glossary/world-models/
% https://github.com/JiahuaDong/Awesome-World-Models
% https://physicsworldmodel.org
There is growing interest in extending world models \cite{ding2025understanding} beyond virtual environments to the natural sciences \cite{wang2023scientific}, with the aim of learning how physical and biological systems evolve and, where applicable, respond to interventions. 
Recent work spans earth-system forecasting \cite{gong2026earth,luo2026eo}, physics-informed weather forecasting \cite{park2025pint}, predictive representation learning for collider physics \cite{bardhan2025hepjepa}, virtual-cell simulation under biological perturbations \cite{wei2026vcworld}, and process-level modeling of multi-stage lithography \cite{jiang2026lithodreamer}. Recent medical works learn anatomical structure from radiographs \cite{yue2025chexworld} or simulate treatment-conditioned tumor evolution \cite{yang2025medicalworldmodel}. 
These studies show the value of world models where real-world experiments are costly or limited, yet astronomy, where sources are observed passively rather than experimentally controlled, remains largely unexplored.

% % % % % % % % % 
\noindent\textit{\textbf{Our focus.}}
% v1 version
% We mainly study long-horizon forecasting of astronomical evolution from sparse, irregular observations.
% We connect predictions of future evolution to the identification of scientifically informative observation windows.
% This setting calls for evaluating both forecast accuracy across prediction horizons and the ability to anticipate these windows using only observations available at prediction time.
% v2 version
% To our knowledge, {\ourmodel} is the first astronomical world model to combine a recursive loop with explicit memory reconfiguration for long-horizon transient forecasting. As sparse, irregular observations accumulate, it continually reconfigures bounded memory to refine its latent state, which then serves as the starting point for subsequent forecasts. This sustains the forecasting loop as observation histories grow, while self-consistency supervision encourages consistent latent evolution across prediction horizons.
% v3 version
We present {\ourmodel}, a world modeling framework for astronomical transient forecasting. Our main focus is on building a recursive update--predict loop and sustaining it through three complementary designs: (a) adapting world-model conditioning to astronomy through elapsed time and observing configuration, specifying when and how a source is observed; (b) maintaining an updatable, bounded memory layer to manage a growing observation history; and (c) learning reliable latent dynamics through explicit self-consistency regularization.
% {\ourmodel} can potentially serve as a general framework for diverse tasks in time-series forecasting, with the resulting forecasts informing the timing of follow-up observations.

% modeling transient dynamics across sparse, irregular observations, for long-horizon transient forecasting. Alongside future brightness, these forecasts provide estimates of peak timing and remaining detectability, which may help inform the timing of follow-up observations.
% 
% To our knowledge, {\ourmodel} is the first astronomical world model to combine a recursive loop with explicit memory reconfiguration for long-horizon transient forecasting.  This connects successive observing epochs into a continuously updated picture of an unfolding event. Such forecasts can help astronomers anticipate key evolutionary phases, including peak brightness and fading detectability, and reassess the timing of follow-up as new evidence becomes available.

\section{Methodology}

\subsection{Overview of \ourmodel}\label{sec:model_overview}

% 天文学这种观测科学，action 是不影响 transit 的，只是影响我们看到什么。这个和general 的 world model 有区别。
% \noindent\textbf{Motivation.}
% We build a latent world model that updates a transient's state as observations arrive and predicts its future evolution. In controlled environments, actions can change the object's state; astronomical observations instead measure a source evolving independently of the observer. We therefore express observation choices through \emph{when} to observe, an elapsed-time interval, and \emph{how}, the observing conditions.
% Elapsed time determines how far the state is advanced, while observing conditions determine how the source is measured.

Astronomical transients themselves evolve regardless of whether or how they are observed. As shown in \figref{fig:astroWM}, we formulate {\ourmodel} as a recursive update--predict loop conditioned on two variables: elapsed time and observing configuration. The former specifies how far to advance the latent state, while the latter specifies how the source is measured.
We next present a naive formulation of this loop, which we extend in the following subsections.

% \sout{An astronomical transient evolves whether or not it is observed.
% In real environment, an agent's actions can shape the subsequent state; in astronomy, observing choices determine what we can measure about a source that evolves independently of the observer.
% Astronomical world modeling must therefore distinguish \emph{how the source evolves} from \emph{how it is observed}.
% We therefore formulate astronomical world modeling as a process conditioned on two variables: \textit{elapsed time}, which specifies how far to advance the latent state, and \textit{observing configuration}, which specifies where and how the source is observed.}

% world model 核心公式，后续call back 这里。
\noindent\textbf{Preliminaries.}
A latent world model condenses an observation history into a state and predicts how that state evolves \cite{ha2018worldmodels,hafner2019learning,hafner2020dreamer}. We adapt this formulation to astronomical transients. Each alert defines an observation step $i$, acquired at time $t_i$. 
The representation model $p_{\theta}$ updates the latent state $\mathbf{s}_i$ from the accumulated observations $\mathbf{o}_{\le i}$:
\begin{equation}
\textit{updates after observing:}\quad
p_{\theta}\!\left( \mathbf{s}_{i} \mid \mathbf{o}_{\le i} \right).
\label{eq:3_1_1}
\end{equation}
We use $\Delta\geq0$ for the elapsed time, in days, between an earlier time and a later observation. Before the $(i+1)$-th observation  becomes available, the dynamics model $q_{\phi}$ predicts the future state $\hat{\mathbf{s}}_{i+1}$ using $\Delta=t_{i+1}-t_i$:
% conditioned on the current state $\mathbf{s}_i$ and the elapsed time $\Delta$ from the current observation to the next one:
\begin{equation}
\textit{predicts before observing:}\quad
q_\phi\!\left(\hat{\mathbf{s}}_{i+1}\mid\mathbf{s}_i,\Delta\right).
\label{eq:3_1_2}
\end{equation}
To this end, $\hat{\mathbf{s}}_{i+1}$ is corrected after incorporating the new observation records to obtain $\mathbf{s}_{i+1}$, forming a \textit{recursive update--predict loop} parameterized by $\theta$ and $\phi$.

\subsection{Heterogeneous State Representation}

\noindent\textbf{Input encoding.}
At each observation step $i$, we map five input streams into latent representations, each with a dedicated encoder.
% : an image triplet, photometry, observing conditions, acquisition time, and source context.
% We represent time through relative intervals $\Delta$, giving five input streams with dedicated encoders.
% 
\noindent\textbf{(a)} Photometry.
A measurement $\mathbf{P}_i$ contains the difference flux and its reported uncertainty. An MLP encodes them into $\mathbf{p}_i\!=\!f_p(\mathbf{P}_i)\!\in\!\mathbb{R}^{32}$.
\noindent\textbf{(b)} Transient images. 
We stack the science, reference, and difference image cutouts centered on the transient into a three-channel image $\mathbf{X}_i \!\in\!\mathbb{R}^{3\times63\times63}$. After per-channel normalization, a convolutional encoder $f_v$ maps it into a visual representation $\mathbf{x}_i\!=\!f_v(\mathbf{X}_i)\!\in\!\mathbb{R}^{256}$.
\noindent\textbf{(c)} Elapsed time.
For a past observation acquired at $t_j$, we subtract its acquisition time from the current time $t_i$, giving $\Delta=t_i-t_j$. Logarithmic Fourier features \cite{vaswani2017attention,tancik2020fourier} followed by a learned linear projection with bias produce the embedding $\boldsymbol{\delta}\!=\!f_t(\Delta)\!\in\!\mathbb{R}^{32}$ of $\Delta$.
\noindent\textbf{(d)} Observing configuration.
This comprises the passband, limiting depth, seeing, exposure time, and instrument. An MLP jointly encodes these configurations $\mathbf{C}_i$ at step $i$ into $\mathbf{c}_i\!=\!f_c(\mathbf{C}_i)\in\mathbb{R}^{32}$.
% The encoder is shared between past and future observing conditions.
% 
% At the current observation step $i$, we encode \YL{we compute} the elapsed time $\Delta = t_i-t_j$ since each observation $j\leq i$, measured in days. The encoder computes logarithmic Fourier features of $\Delta$ and applies a learned linear projection with bias, producing the time embedding  $\delta=f_t(\Delta)\in\mathbb{R}^{32}$.
% \YL{Confusing definition of $\Delta,\delta$ and different from previous definition.}
% 
\noindent\textbf{(e)} Static context.
% 在我们关注的预测时间范围内，基本不变的天体及其环境信息。
% We treat the source environment as static over the forecasting horizon. 
It represents properties of the source and its environment that remain approximately constant over the forecasting horizon.
A convolutional encoder extracts feature representations from the Pan-STARRS1 $g/r/z$ image $\mathbf{X}^c\in\mathbb{R}^{3\times128\times128}$ centered on the transient. An MLP combines these features with catalog attributes $\mathbf{K}\in\mathbb{R}^{4}$ to obtain $\mathbf{e}=f_e(\mathbf{X}^c,\mathbf{K})\in\mathbb{R}^{64}$.
% Specifically, a convolutional encoder extracts visual features from the Pan-STARRS $g/r/z$ image $\mathbf{X}^c \in \mathbb{R}^{3\times128\times128}$ centered on the transient, which are then fused with catalog attributes $\mathbf{K} \in \mathbb{R}^{4}$ using an MLP to obtain the context embedding: $\mathbf{e}=f_e(\mathbf{X}^c,\mathbf{K})\in\mathbb{R}^{64}$.
% \YL{Why use capital letter for $\mathbf{K}$?}

\noindent\textbf{Representation fusion.} Input streams (a--d) together form the $i$-th observation record, whereas the static context (e) is shared by the whole event and enters the state update separately (\equref{eqn:state_update}).
A linear layer followed by layer normalization, $f_m$, combines these four representations
% the visual, photometric, observing-condition, and time representations 
into a record state $\mathbf{m}^{\mathrm{F}}_i$. Time embeddings are recomputed relative to the latest observation at each step. We get fused features:
% \blue{We retain a single observation index for clarity; when a record is reused in a later window, its time embedding is recomputed relative to that window's current time:}
\begin{equation}
\mathbf{m}^{\mathrm{F}}_i=f_m\big(\mathbf{p}_i,\mathbf{x}_i,\mathbf{c}_i,\boldsymbol{\delta}\big).
\end{equation}

\subsection{State Updates with Memory Reconfiguration}\label{sec:state_updates_memory}

A transient's history keeps growing over time. Retaining every observation preserves all evidence, but storage and per-alert computation grows with history length.
We instead keep a bounded memory and \textbf{reconfigure} it whenever a new observation arrives. 
This reconfiguration operates at two timescales. \textbf{(a)} Short-term buffering retains the latest observations verbatim, preserving the recent evidence that determines the event's current phase. \textbf{(b)} Long-term consolidation distills the history into a fixed-size memory vector under two policies: a \textit{writing} policy controls how strongly each observation contributes, and a \textit{forgetting} policy decides how quickly stored content decays.
% 
% Both policies follow principles of human hippocampal memory, where violated predictions drive the encoding of new information \cite{bein2020mnemonic}
% and the updating of existing traces \cite{sinclair2021prediction}, 
% and stored traces decay with time \cite{hardt2013decay}.
Both policies are inspired by research suggesting that prediction errors can favor hippocampal encoding \cite{bein2020mnemonic} and that active forgetting can weaken memory traces over time \cite{hardt2013decay}.
The reconfigured memory finally corrects the predicted state into the current state. We describe each design below.

% \sout{Studies of human hippocampal memory link violations of memory-based predictions to a shift toward encoding new information~\cite{bein2020mnemonic} and to updating existing memories~\cite{sinclair2021prediction}.  
% Inspired by this principle, {\ourmodel} combines a short-term memory of recent observations with a fixed-size long-term memory. Predictive surprise controls how strongly new evidence is written, while elapsed time controls the decay of the stored trace.}
% % 天文学家观测的时候就是要参考近期和长期事件，所以我们也按照这个思路设计。
% % https://arxiv.org/pdf/2610.26825 
% Astronomers judge a transient by both its current phase from the latest observations and its long-term history~\cite{fremling2020zwicky}. 
% We therefore update the state through a \textit{recent memory} that keeps the latest observations verbatim and a \textit{persistent memory reconfiguration} that accumulates the whole history at a constant cost, in the spirit of memory-native models~\cite{}.

\noindent\textbf{Short-term buffering.}
To capture recent changes, we feed the fused features  $\mathbf{m}^{\mathrm{F}}_i$ of $i$-th observation and up to $l-1$ preceding observations into a standard transformer encoder $f_s$ in chronological order. The normalized output token at observation $i$ forms the short-term memory:
\begin{equation}
\mathbf{m}^{\mathrm{S}}_i=f_s\big(\mathbf{m}^{\mathrm{F}}_{i-l+1},\dots,\mathbf{m}^{\mathrm{F}}_i\big).
\end{equation}

% \YL{The notation of $L$ here is repeat with the $L$ below. I suggest to us $l$ here.}
% This pathway combines the visual token $\mathbf{x}_i$ of the current observation with the photometric tokens of the $L$ most recent alerts to capture ongoing event dynamics. A transformer encoder $f_s$ attends across them and yields a phase representation.
% \begin{equation}
%     \mathbf{m}^{\mathrm{S}}_i = f_s\big(\mathbf{x}_i,\,\mathbf{p}_{(i-L+1):i}\big).
% \end{equation}
% The window pairs the flux history, which shows how the source is changing, with the current image, which shows what it looks like now; older images add little to the current phase and are already held by the persistent memory.

%Persistent memory reconfiguration.
\noindent\textbf{Long-term consolidation.}
We maintain a bounded memory vector $\mathbf{m}^{\mathrm{L}}_i$,
% $\mathbf{m}^{\mathrm{L}}_i\!\in\!\mathbb{R}^{d}$
initialized to zero and updated once per incoming observation. Its update considers two choices: how much new evidence to write, and how much of the old trace to retain over time.
\noindent\textit{(a) Surprise-gated writing policy.} Before incorporating observation $i$, we advance the previous state $\mathbf{s}_{i-1}$ by $\Delta\!=\!t_i\!-\!t_{i-1}$ to obtain the future state $\hat{\mathbf{s}}_i$ using the dynamics in \secref{sec:state_dynamics}. For the first observation, $\hat{\mathbf{s}}_1\!=\!\mathbf{0}$. 
The downstream task-specific head decodes this prior into a predictive distribution
% $\hat p_i(y)$
over the difference flux of observation $i$. We quantify surprise $r_i$ based on the log-likelihood gap between the measured flux $y_i$ and the most likely flux under this predictive distribution.
% the predictive distribution $\hat p_i(y)$. 
Greater surprise triggers stronger writing through a gate with learnable $\kappa$: $g_i\!=\!1-(1+r_i)^{-\kappa}$.
% 完整复杂版，上面是缩减简化过的。
% \underline{\textit{(a) Surprise-gated writing.}} Inspired by the hippocampal principle above, an observation is written in proportion to how much it violates the model's own prediction.
% Before observation $i$ is read, we feed the previous state $\mathbf{s}_{i-1}$ and the elapsed time $\Delta$ between observations $i-1$ and $i$ into the dynamics model to obtain the predicted state $\hat{\mathbf{s}}_i=q_\phi(\mathbf{s}_{i-1},\Delta)$, and decode it under the observing conditions $\mathbf{C}_i$ with the readout (\secref{sec:readout}) into a predictive distribution $\hat{p}_i(y)$ of the flux that observation $i$ will measure. We then compare the measured flux $y_i$ with this prediction and define the surprise as the log-likelihood distance from the most probable flux $y^{\star}_i=\arg\max_y\hat{p}_i(y)$: $r_i=\sqrt{2\big[\log\hat{p}_i(y^{\star}_i)-\log\hat{p}_i(y_i)\big]}$ Then the surprise is mapped to a write gate $g_i=1-(1+r_i)^{-\kappa}$, with a learnable $\kappa>0$, so that an observation matching the prediction ($r_i=0$) writes nothing and a more surprising one writes more.
% 
\noindent\textit{(b) Time-aware forgetting policy.}
% Memory traces decay with the time that has passed since they were formed \cite{hardt2013decay}. 
Then, we map the elapsed time $\Delta$ between consecutive observations to a forgetting rate $a_i$, with a learnable decay timescale $\tau>0$: $a_i=1-e^{-\Delta/\tau}$.
% % % % NOTE % % % % % % 
% 完整复杂版，上面是缩减简化过的
% % % % NOTE % % % % % % 
% Memory traces decay with the time that has passed since they were formed~\cite{ebbinghaus1885gedachtnis,hardt2013decay}. Accordingly, the elapsed time $\Delta$ between observations $i-1$ and $i$ is mapped to a forgetting rate $a_i=1-e^{-\Delta/\tau}\in[0,1)$ with a learnable timescale $\tau>0$, so that the memory is forgotten according to the physical time that has passed rather than the number of observations received.

\noindent\textbf{Memory \& state updating.}
% With the writing gate $g_i$ and the forgetting rate $a_i$, we update the future state with reconfigured memories.
% First, a linear layer followed by layer normalization, $f_w$, transforms the fused state $\mathbf{m}^{\mathrm{F}}_i$ into new content. The write gate assigns weight $g_i$ to this content and $1-g_i$ to the previous memory retained after forgetting:
% 
We first use the forgetting rate $a_i$ to scale the previous long-term memory by $1-a_i$.
The writing gate $g_i$ then combines this retained memory with the fused state $\mathbf{m}^{\mathrm{F}}_i$, using weights $1-g_i$ and $g_i$, respectively:
\begin{equation}
\mathbf{m}^{\mathrm{L}}_i
=(1-g_i)\cdot(1-a_i)\cdot\mathbf{m}^{\mathrm{L}}_{i-1}
+g_i \cdot \mathbf{m}^{\mathrm{F}}_i.
\label{eq:longterm}
\end{equation}
% 
% With both memories updated, we use them to correct the predicted state $\hat{\mathbf{s}}_i$.
% \blue{The updated memories then correct the predicted state $\hat{\mathbf{s}}_i$.}
% This prediction is obtained by advancing $\mathbf{s}_{i-1}$ to time $t_i$ using $q_\phi$, before incorporating observation $i$.
Combining $\hat{\mathbf{s}}_i$ with both updated memories and the static context $\mathbf{e}$ yields the current state $\mathbf{s}_i$, completing the first stage of our recursive loop. \equref{eq:3_1_1} can be extended as:
\begin{equation}\label{eqn:state_update}
\mathbf{s}_i
=p_\theta\big(\hat{\mathbf{s}}_i,\mathbf{m}^{\mathrm{S}}_i,\mathbf{m}^{\mathrm{L}}_i,\mathbf{e}\big),
\end{equation}
where \(p_\theta\), for simplicity, is implemented using an MLP.

\begin{table*}[t!]
\centering
\caption{\textbf{Dataset statistics.} 
Data source: D1) ZTF Bright Transient Survey \cite{fremling2020zwicky,perley2020zwicky}; D2) ZTF public alerts \cite{patterson2019zwicky}; D3) Pan-STARRS1 images \cite{chambers2016pan}; D4) ZTF forced photometry \cite{masci2023new}; D5) ZTF exposure records from IRSA \cite{masci2019zwicky}.
Here, \#Trans. and \#Obs. denote the number of detected transients and individual observations in each split, respectively, with periods given as the month/year of peak brightness.}
\label{tab:dataset}
\scriptsize
\renewcommand{\arraystretch}{1.3}
\renewcommand{\tabcolsep}{1.35mm}
% \vspace{-5pt}
\begin{tabular}{r|c|crr|crr|crr}
\hline
&& \multicolumn{3}{c|}{Training split} & \multicolumn{3}{c|}{Validation split} & \multicolumn{3}{c}{Testing split} \\
\cline{3-11}
Transient forecasting task & Source & Period & \#Trans. & \#Obs. & Period & \#Trans. & \#Obs. & Period & \#Trans. & \#Obs. \\
\hline
World model pretraining (\secref{sec4:pretraining}) & D1$\sim$D3 & 06/2018$\sim$12/2022 & 2,870 & 77,395 & 01/2023$\sim$12/2023 & 537 & 13,141 & 01/2024$\sim$03/2026 & 1,234 & 33,561 \\
Time-to-peak prediction (\secref{sec4:downstream_1}) & D1$\sim$D3 & 06/2018$\sim$12/2022 & 1,521 & 44,955 & 01/2023$\sim$12/2023 & 299 & 8,042 & 01/2024$\sim$01/2026 & 700 & 19,992 \\
Detectability window estimation  (\secref{sec4:downstream_2}) & D1$\sim$D5 & 06/2018$\sim$12/2021 & 406 &12,044 & 01/2022$\sim$12/2022 & 101 & 3,498 & 01/2023$\sim$12/2023 & 88 & 2,377 \\
Color evolution forecasting (\secref{sec4:downstream_3}) & D1$\sim$D3 & 06/2018$\sim$12/2022 & 2,620 & 74,506 & 01/2023$\sim$12/2023 & 459 & 12,100 & 01/2024$\sim$03/2026 & 1,039 & 31,188 \\
\hline
\end{tabular}
\end{table*}
%%%%%%%%%%%%%%%%%%%

\subsection{State Dynamics with Self-consistency}
\label{sec:state_dynamics}

The other half of the recursive loop forecasts the future state over an elapsed time $\Delta\!=\!t_{i+1}\!-\!t_i$. Since observations are irregularly spaced in time, the $\Delta$ is arbitrary rather than fixed. A natural design is a \emph{arbitrary-horizon transition}  that takes $\Delta$ as input and reaches any horizon in a single hop.
%
% \sout{Specifically, the dynamics model $q_\phi$ advances the current state $\mathbf{s}_i$ by $\Delta$ to a future state through two-layer MLPs with a time-gated residual connection \DJI{what is this?}. This gate vanishes at $\Delta\!=\!0$, ensuring $q_\phi(\mathbf{s},0)=\mathbf{s}$.
% Thus, \equref{eq:3_1_2} is reformulated for any horizon $\Delta\ge0$ as:}
%
Specifically, the dynamics model $q_\phi$ uses an MLP to predict the next state from $\mathbf{s}_i$ and $\Delta$.
% This evolution is scaled by a time-dependent factor $1-e^{-\Delta/\tau_q}$, with a learnable timescale $\tau_q$, and then added to $\mathbf{s}_i$. 
When $\Delta\!=\!0$, \ie, no time has elapsed, $q_\phi(\mathbf{s},0)=\mathbf{s}$, which means the state does not change.
% The factor is zero at $\Delta\!=\!0$, so $q_\phi(\mathbf{s},0)=\mathbf{s}$, which means the state does not change.
% without elapsed time. 
Thus, \equref{eq:3_1_2} is reformulated as:
\begin{equation}\label{eq:transition}
\hat{\mathbf{s}}_{i+1} = \hat{\mathbf{s}}(t_i+\Delta)=q_\phi(\mathbf{s}_i,\Delta).
\end{equation}
% \begin{equation}
% q_\phi(\mathbf{s},\Delta)=\mathbf{s}+\underbrace{\big(1-e^{-\Delta/\tau_q}\big)}_{\text{time gate}}\cdot\underbrace{f_q(\mathbf{s},\Delta)}_{\text{two-layer MLP}}
% \end{equation}

This design is simple; the difficulty lies in learning latent dynamics.
We thus propose two self-consistency principles to explicitly regularize the latent evolution.
\textbf{(a)} First, \emph{next-hop prediction} trains the dynamics to accurately predict the next-hop state.
However, this principle alone does not ensure agreement between a long prediction and a sequence of shorter ones. For example, starting from the same state, a single 10-day hop may disagree with a 4-day hop followed by a 6-day hop.
\textbf{(b)} We thus introduce \emph{multi-hop invariance} to encourage predictions to reach the same future state regardless of how the interval is split, without incorporating intermediate observations.

\noindent\textbf{Next-hop prediction.}
We train the dynamics model $q_{\phi}$ to anticipate the state obtained after the next observation, providing supervision directly in latent space. With $\Delta$, we minimize the difference between the predicted and observation-updated states. 
To prevent this loss from reducing the mismatch by directly changing the state representations, the stop-gradient operator $\texttt{sg}$ blocks gradients through both the input state $\mathbf{s}_i$ and the target state $\mathbf{s}_{i+1}$, while retaining gradients through $q_\phi$. The loss for next-hop prediction is:
\begin{equation}
\mathcal{L}_{\mathrm{nhp}}
=\left\|
q_\phi\big(\texttt{sg}(\mathbf{s}_i),\Delta\big)
-\texttt{sg}(\mathbf{s}_{i+1})
\right\|_2^2
\label{eq:prior_loss}
\end{equation}
% \begin{equation}
% \mathcal{L}_{\mathrm{pred}}=\big\|\,\hat{\mathbf{s}}_{i+1}-\mathbf{s}_{i+1}\big\|_2^2
% \end{equation}

\noindent\textbf{Multi-hop invariance.}
% \equref{eq:prior_loss} supervises only the gap to the next observation. For the remaining horizons, no latent target is available, so we constrain the predictions against one another.
% Predictions at the same future time should agree whether the interval is traversed directly or in two stages, without incorporating intermediate observations. 
% To regularize the consistency between direct and its composed forecasts, we further encourage semigroup consistency by splitting a queried interval $\Delta$ at $\rho\sim\mathcal{U}(0.2,0.8)$. The disagreement between the two predictions is the consistency gap, and the loss is its squared $\ell_2$ distance:
We further encourage semigroup consistency: starting from the same state, a direct forecast over $\Delta$ should agree with two successive forecasts over $\rho\cdot \Delta$ and $(1-\rho) \cdot \Delta$, where $\rho\sim\mathcal{U}(0.2,0.8)$. We call the disagreement between the two resulting states the consistency gap and minimize their squared $\ell_2$ distance:
\begin{equation}
\label{eq:cons}
\mathcal{L}_{\mathrm{mhi}}=\big\|\,q_\phi(\mathbf{s}_i,\Delta)-q_\phi\big(q_\phi(\mathbf{s}_i,\rho\cdot\Delta),(1-\rho)\cdot\Delta\big)\big\|_2^2
\end{equation}
%%%%%%%%%%%%

% Second, we supervise the evolution process itself. Physically, how a source evolves over $\Delta$ days does not depend on whether it is observed in between, so predicting $\Delta$ days ahead in one step should give the same state as predicting in two consecutive steps of $\rho\Delta$ and $(1-\rho)\Delta$ days. We therefore use the consistency loss
% where $\rho$ is drawn uniformly from $[0.2,0.8]$ at each training step.
% \noindent\textbf{\blue{Wait for a theoretical elevation...}} 
% 等待理论包装

\noindent\textbf{Learning objective.}
To this end, we pretrain {\ourmodel} on survey observations through the recursive update--predict loop. As new observations arrive, the model updates its latent state and predicts future states at queried times. To learn predictive and consistent dynamics, we complement flux supervision with the two latent regularizers introduced above. After pretraining, we then freeze {\ourmodel} and train only a prediction head (\ie, a single MLP) per task on its predicted dynamics and task-specific samples. Please refer to \secref{sec:experiments} for more experimental validations.
% The heads predict a peak-time distribution with cross-entropy (\secref{sec4:downstream_1}), a detectability survival curve with censored NLL (\secref{sec4:downstream_2}), and a Gaussian color distribution with Gaussian NLL (\secref{sec4:downstream_3}).

% Our overall pretraining objective is
% \begin{equation}
% \mathcal{L}
% =
% \lambda_{\mathrm{1}}\cdot\mathcal{L}_{\mathrm{flux}}
% +\lambda_{\mathrm{2}}\cdot\mathcal{L}_{\mathrm{nhp}}
% +\lambda_{\mathrm{3}}\cdot\mathcal{L}_{\mathrm{mhi}},
% \end{equation}
% % 
% where $\lambda$ controls 
% where $\mathcal{L}_{\mathrm{nhp}}$ and $\mathcal{L}_{\mathrm{mhi}}$ regularize next-hop prediction and multi-hop consistency, respectively, with weights $\lambda_{\mathrm{p}}$ and $\lambda_{\mathrm{c}}$.

% A readout maps these predicted states and the target observing conditions to distributions over future difference flux.

\noindent\textbf{What \equref{eq:cons} guarantees.}
% Two facts make this consistency term more than a heuristic (Appendix~\ref{app:guarantees}).
% Two facts, both proved in the appendix, make this consistency term more than a heuristic.
Two facts, proved in the appendix \secref{app:guarantees}, make this term more than a heuristic.
\textbf{(a)} Exactness. 
% The time gate makes $q_\phi(\mathbf s,0)=\mathbf s$, and a zero residual
Since $q_\phi(\mathbf s,0)\!=\!\mathbf s$, a zero residual 
in \equref{eq:cons} for $\rho\!\in\![0.2,0.8]$ already forces the full semigroup law $q_\phi\big(q_\phi(\mathbf s,a),b\big)\!=\!q_\phi(\mathbf s,a+b)$ for every split of every horizon up to 30\,days; $q_\phi$ is then the solution operator of an autonomous ODE on the latent state. A single evaluation thus returns what an ODE solver obtains by integration.
% $q_\phi$ is then the solution operator of an autonomous ODE on the latent state (Proposition~\ref{prop:exact}) --- what an ODE solver obtains by integration, here in one evaluation. 
% 
\textbf{(b)} Error propagation. The forecast error at horizon $\Delta$  is at most the residual of \equref{eq:cons} at $\Delta$ plus $(1+L)$ times the error at $\Delta/2$, with $L$ a Lipschitz constant of $q_\phi(\cdot,\Delta/2)$;
% (Proposition~\ref{prop:bound})
unrolled, the error at a month is controlled by the error at the densely supervised short gaps and the residuals in between, and that residual is exactly \equref{eq:cons} at $\rho=\tfrac12$, which we monitor at evaluation. 
Both facts concern the structure of the dynamics; the supervised losses fix their content. Under the semigroup law, an exact next-hop match carries over to every later alert, so $\mathcal{L}_{\mathrm{nhp}}$ extends through \equref{eq:cons} to longer horizons, while the flux supervision ties those states to measured fluxes.
\begin{table*}[!t]
\centering
\caption{\textbf{Results on world modeling pretraining} (\secref{sec4:pretraining}). The ``\textit{All transients}'' group covers all test cases with peak magnitude \(m \leq 18.5\). We also report three subsets defined by peak magnitude: saturated ($m < 13$), bright-end ($13 \leq m < 14.5$), and nominal ($14.5 \leq m \leq 18.5$). Checkmarks indicate photometric (Phm.) and visual (Vis.) inputs. $\downarrow$ means lower is better, and the best in each column is bold.
}
\label{tab:stageI}
\scriptsize
\renewcommand{\arraystretch}{1.35}
\renewcommand{\tabcolsep}{1.42mm}
% \vspace{-5pt}
\begin{tabular}{r|r|cc|rrr|rrr|rrr|rrr}
\hline
% 星等范围 饱和区域（目标太亮，探测器可能发生像素饱和）、亮端区域（相对较亮的目标）、常规区域（正常观测亮度范围）
&&& &\multicolumn{3}{c|}{\textit{All transients}} 
&\multicolumn{3}{c|}{\textit{Saturated transients}} 
&\multicolumn{3}{c|}{\textit{Bright-end transients}} 
&\multicolumn{3}{c}{\textit{Nominal transients}} \\
\cline{5-16}
Model &Venue &Phm. &Vis. &
NLL$\downarrow$ & RMSE$\downarrow$ & CRPS$\downarrow$ &
NLL$\downarrow$ & RMSE$\downarrow$ & CRPS$\downarrow$ &
NLL$\downarrow$ & RMSE$\downarrow$ & CRPS$\downarrow$ &
NLL$\downarrow$ & RMSE$\downarrow$ & CRPS$\downarrow$ \\
\hline
ODE-RNN \cite{rubanova2019latent} & NeurIPS 19 & \checkmark &
& 3.77 & 140.66 & 13.81
& 9.14 & 3266.35 & 1725.93
& 7.23 & 636.21 & 275.14
& 3.74 & 34.34 & 9.54 \\
Neural Flows \cite{bilovs2021neural} & NeurIPS 21 & \checkmark &
& 4.24 & 213.86 & 43.22
& 11.32 & 4531.87 & 17282.70
& 11.31 & 1268.77 & 449.28
& 4.18 & 68.29 & 14.49 \\
ATAT \cite{cabrera2024atat} & A\&A 24 & \checkmark &
& 3.73 & 122.79 & 13.04
& 8.83 & 2795.66 & 1387.93
& 7.49 & 584.85 & 261.56
& 3.70 & 34.08 & 9.37 \\
SELDON \cite{wu2026seldon} & AAAI 26 & \checkmark &
& 3.78 & 152.04 & 14.98
& 9.94 & 3519.46 & 2053.11
& 7.43 & 711.53 & 318.33
& 3.75 & 35.84 & 9.95 \\
MOSES \cite{yalavarthi2026reliable} & ICLR'26 & \checkmark &
& 3.87 & 140.89 & 15.87
& 9.53 & 3242.29 & 1725.69
& 7.44 & 637.83 & 292.15
& 3.84 & 38.33 & 11.51 \\
TiRex-2 \cite{podest2026tirex} & NeurIPS 26 & \checkmark &
& 79.80 & 221.22 & 34.86
& 55.68 & 4905.94 & 2251.99
& 101.80 & 1011.97 & 522.58
& 79.70 & 79.31 & 28.38 \\
NightLANP \cite{chaini2026probabilistic} & arXiv 26 & \checkmark &
& 8.12 & 142.67 & 25.55
& 10.60 & 3046.08 & 1835.05
& 91.96 & 734.76 & 441.37
& 7.58 & 54.74 & 20.15 \\
%
% AstroWM & Ours & \checkmark &
% & 3.62 & 129.99 & 12.32
% & 8.80 & 3023.98 & 1529.28
% & 6.90 & 582.10 & 240.04
% & 3.59 & 31.64 & 8.56 \\
% \hline
%
I-JEPA \cite{assran2023self} & CVPR 23 & \checkmark & \checkmark
& 4.06 & 143.18 & 16.81
& 9.35 & 3266.82 & 1780.66
& 7.61 & 679.28 & 323.14
& 4.03 & 39.16 & 12.18 \\
BTSbot \cite{rehemtulla2024zwicky} & ApJ 24 & \checkmark & \checkmark
& 4.21 & 143.23 & 15.91
& 9.33 & 3305.34 & 1800.57
& 7.28 & 656.22 & 290.74
& 4.18 & 36.90 & 11.45 \\
DreamerV3 \cite{hafner2025mastering} & Nature 25 & \checkmark & \checkmark
& 4.31 & 142.23 & 16.99
& 9.88 & 3270.72 & 1941.19
& 8.03 & 652.52 & 317.10
& 4.28 & 38.05 & 12.15 \\
ORACLE-2O \cite{shah2026leveraging} & arXiv 26 & \checkmark & \checkmark
& 4.09 & 141.93 & 15.22
& 9.31 & 3276.56 & 1751.33
& 7.44 & 653.58 & 295.03
& 4.06 & 36.02 & 10.80 \\
\hline
\rowcolor{blue!5}
\textbf{AstroWM} & \textbf{Ours} & \checkmark & \checkmark
& \textbf{3.51} & \textbf{114.69} & \textbf{11.46}
& \textbf{8.46} & \textbf{2622.68} & \textbf{1232.93}
& \textbf{6.91} & \textbf{528.03} & \textbf{217.72}
& \textbf{3.48} & \textbf{32.36} & \textbf{8.29} \\
\hline
\end{tabular}
\end{table*}
%%%%%%%%%%%%%%%%%%%%%%%%%%%%%

\section{Experiments}\label{sec:experiments}

% In \secref{sec:general_setup}, we describe the dataset, baselines, and evaluation protocol. We then evaluate {\ourmodel} on its pretraining task of future-observation forecasting (\secref{sec4:pretraining}) and extend it to three transient discovery tasks (\secref{sec4:downstream_1}, \secref{sec4:downstream_2}, and \secref{sec4:downstream_3}). Finally, we discuss some promising directions in \secref{sec4:outlooks}.

\subsection{Benchmark Construction}
\label{sec:general_setup}

\noindent\textbf{Data collection.}
We reorganize astronomical observations from the Zwicky Transient Facility (ZTF \cite{bellm2019zwicky}) into a transient forecasting benchmark.
Our sample comprises spectroscopically classified transients with peak magnitude $m\leq18.5$ in the ZTF $g$ or $r$ band from the ZTF Bright Transient Survey \cite{fremling2020zwicky,perley2020zwicky}.
For each transient, we collect its public alerts \cite{patterson2019zwicky}, each containing a photometric measurement $\mathbf{P}_i$ and an image triplet $\mathbf{X}_i$, together with a pre-explosion Pan-STARRS1 $g/r/z$ image \cite{chambers2016pan} and its catalog attributes of the nearest Pan-STARRS1 source.

% Each transient is assigned to a split by the year in which it reached peak brightness, so the training, validation, and testing periods do not overlap.

\noindent\textbf{Temporal leakage control.}
% We prevent data leakage in three ways. 
% First, each transient is assigned to a split by the year in which it reached peak brightness, so the training, validation, and testing periods do not overlap.
% And second, at each observation step, the model only reads the alerts received up to that time, and the context is built from the pre-explosion Pan-STARRS1 image and the catalog attributes already contained in the first alert.
As summarized in \tabref{tab:dataset}, we assign each transient to the training, validation, or test split by its year of peak brightness, with no peak year shared across splits.
% At each prediction step, the model receives only transient alerts available up to that time.
% Its static context is restricted to the pre-explosion Pan-STARRS1 image and the catalog attributes before such transient alerting.
%Its static context is restricted to the pre-explosion Pan-STARRS1 image and catalog attributes, both of which predate the transient.
% Together, these controls prevent temporal leakage across splits and at each prediction step.
At each prediction step, the model uses all alerts from the same transient up to and including the current one. Static context is restricted to Pan-STARRS1 imaging and catalog attributes derived from pre-explosion observations of the transient's sky region. These restrictions prevent later observations from being used at prediction time.

\noindent\textbf{Benchmark overview.}
% We examine the evolution of transients through four long-horizon forecasting tasks: how bright the source will be (\secref{sec4:pretraining}), when it peaks (\secref{sec4:downstream_1}), how long it remains detectable (\secref{sec4:downstream_2}), and how its color changes (\secref{sec4:downstream_3}). Refer each section for more details.
%The three tasks query different aspects of transient discovery:
We evaluate four aspects of world modeling for transient forecasting. During pretraining, we forecast how bright a source will be (\secref{sec4:pretraining}). We then adapt the pretrained model in three downstream tasks: predicting when a source peaks (\secref{sec4:downstream_1}), how long it remains detectable (\secref{sec4:downstream_2}), and how its color changes (\secref{sec4:downstream_3}). See each section for more details and results as following.

% For the downstream benchmarks, we freeze the pretrained encoders of the above baselines and attach the same task-specific prediction head used by \ourmodel. We also compare with task-specific methods that are designed for each downstream task.  ????

\subsection{World Model Pretraining}
\label{sec4:pretraining}

\noindent\textbf{Task setup.}
% 任务的意义 >>> 天文学定义 + 具体实现 >>> 数据组织(2句左右)
Forecasting a transient's future flux helps astronomers decide whether to continue monitoring \cite{johnson2026low}.
Given past observations and a future observing time and conditions, {\ourmodel} predicts a difference-flux distribution as a mixture of three Student-$t$ distributions \cite{lange1989robust}.
We treat each alert as an observation step and use the difference fluxes measured in subsequent alerts as prediction targets. Non-detections in the alert history carry no flux measurements and are excluded.
% Given the observations of a transient, the time and observing conditions, the model predicts the difference flux that this detection will measure. The prediction is given as a predictive distribution over the flux rather than a single value; \ourmodel outputs it as a mixture of three Student-$t$ distributions. The outputs of the baselines are converted into predictive distributions, and all models are scored by the same evaluation code.

\noindent\textbf{Baselines.}
% As long-horizon forecasting remains underexplored in astronomy,
We consider two categories of baselines that can be technically adapted to our setting.
\textit{(a)} Photometry-only models forecast light curves from the photometric sequences, including continuous-time models for irregularly sampled series (ODE-RNN \cite{rubanova2019latent}, Neural Flows \cite{bilovs2021neural}), a probabilistic forecaster for irregular multivariate series (MOSES \cite{yalavarthi2026reliable}), light-curve models (ATAT \cite{cabrera2024atat}, SELDON \cite{wu2026seldon}, NightLANP \cite{chaini2026probabilistic}), and a time-series foundation model (TiRex-2 \cite{podest2026tirex}).
%
% 混合模型我觉得就分成两类，I-JEPA 是原生只接受图像，然后剩下仨都是本来就接受多模态输入。然后这四个都需要拼一个输出头，因为本身无法输出流量。
\textit{(b)} Multimodal models additionally read images.
The original I-JEPA \cite{assran2023self} reads images only, so we concatenate its visual representation with the photometric entries.
DreamerV3 \cite{hafner2025mastering}, BTSbot \cite{rehemtulla2024zwicky}, and ORACLE-2O \cite{shah2026leveraging} natively support image and numerical inputs.
None of the four directly forecasts flux. For a fair comparison, we attach the same flux head as {\ourmodel} to each model's latent representation to predict the flux distribution.

\noindent\textbf{Training recipe.}
Our {\ourmodel} is trained on a single NVIDIA A100 GPU with a batch size of eight for up to 60 epochs, using early stopping when the negative log-likelihood (NLL) \cite{good1952rational} on validation set fails to improve for ten consecutive checks. For faster convergence and improved stability \cite{xu2026deepseek}, we use Muon \cite{jordan2024muon} for the majority of parameters and AdamW \cite{loshchilov2017decoupled} for the remaining parameters, with respective learning rates of 7.5e-3 and 1e-3. For both optimizers, we use a cosine annealing schedule and set the weight decay to 0.01. Unless otherwise specified, we use the official implementations and recommended settings for all competing baselines, without additional changes.

\noindent\textbf{Evaluation metrics.}
Following probabilistic forecasting evaluations \cite{yalavarthi2024probabilistic}, we assess both distributional and point prediction accuracy.
NLL evaluates the predictive density at the observed flux; lower values indicate higher density assigned to the observations.
The continuous ranked probability score (CRPS) \cite{gneiting2007strictly} compares the predicted probability that flux falls below each threshold with whether the observed flux does, integrating the squared differences over all thresholds. Lower CRPS indicates better agreement between the full predictive distribution and the observed flux.
Root-mean-square error (RMSE) \cite{gneiting2011making} is the square root of the average squared difference between the predictive mean and the observed flux. Lower RMSE indicates more accurate mean flux predictions. 
CRPS and RMSE are reported in nanomaggies (nMgy), while NLL is dimensionless.
% \DJI{metric units? days?}

\noindent\textbf{Benchmark results.}
As shown in \tabref{tab:stageI}, we compare {\ourmodel} with seven photometry-only and four multimodal baselines on world modeling pretraining.
We consistently achieve the lowest NLL, RMSE, and CRPS among all competing methods, both overall and three sub-regime benchmarks. Compared with ATAT, the strongest baseline on all transient, it reduces NLL by 6.27\% , RMSE by 7.06\%, and the CRPS by 13.79\%, respectively.
The joint gains indicate that improved distributional fit is accompanied by more accurate mean flux predictions across the samples.

\begin{figure}[t!]
\centering
\includegraphics[width=\linewidth]{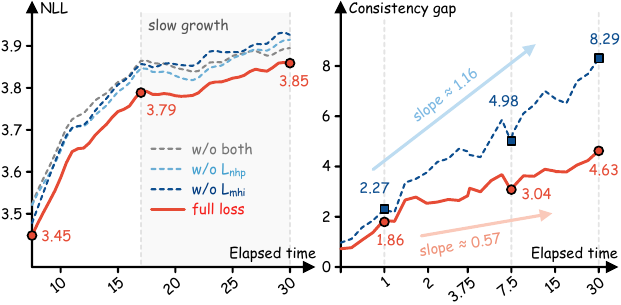}
% \vspace{10pt}
\caption{\textbf{Dynamics quality.}
We report output-space NLL (left) and latent-space consistency gap (right) over $\Delta$ (days).
% 我们present NLL score 和 consistency gap 随着elasped-time horizon 越来越大的趋势变化
% [Left] NLL score \textit{vs.} elapsed time $\Delta$.
% for the full loss and for variants trained without $\mathcal{L}_{\mathrm{nhp}}$, without $\mathcal{L}_{\mathrm{mhi}}$, or without both.
% [Right] Consistency gap \textit{vs.} elapsed time $\Delta$ 
% for the full objective and the variant without $\mathcal{L}_{\mathrm{mhi}}$.
}
\label{fig:loss_ablation}
\end{figure}

\noindent\textbf{Dynamics quality.} 
We assess two behaviors of learned dynamics: how well they predict future flux, and whether their multi-hop predictions are consistent. 
In \figref{fig:loss_ablation}, we compare the full mode with three variants, without $\mathcal{L}_{\mathrm{nhp}}$, without $\mathcal{L}_{\mathrm{mhi}}$, or without both, while retaining flux supervision.
The left panel measures future-flux prediction using NLL, where lower values indicate better predictive likelihood. The full model consistently achieves the lowest NLL across all elapsed-time horizons $\Delta$, yielding the bottom red curve throughout.
%
% \sout{Neither single-loss variant matches the full objective, which \DJI{where did you get these numbers? otherwise you can say tendency} lowers NLL by 0.04--0.09 over 10--30 days relative to removing both.}
% 
The right panel measures the latent-space consistency gap between direct and two-hop state predictions. With multi-hop loss $\mathcal{L}_{\mathrm{mhi}}$ retained, we reduce this gap across different $\Delta$; for example, from 8.29 to 4.63 at 30 days.
% These results support using the two losses together: the full objective gives the best future-flux likelihood in this comparison, while ($\mathcal{L}{\mathrm{mhi}}$) reduces disagreement between the two prediction routes.
% The right panel shows that adding $\mathcal{L}_{\mathrm{mhi}}$ reduces disagreement between direct and two-hop predictions across the evaluated horizons, lowering the 30-day residual from 8.29 to 4.63. The residual also grows more slowly with elapsed time, with a slope of approximately 0.57 versus 1.16. Consequently, the absolute gap between the curves generally widens toward longer horizons. This suggests that the constraint helps limit the growing dependence of future-state predictions on how the elapsed time is partitioned.
%损失函数的引入，对于多跳一致性的稳定维护是非常有效的，特别是在长时距下。
The shallower overall slope of the red curve indicates that $\mathcal{L}_{\mathrm{mhi}}$ limits the growth of the consistency gap, with a larger absolute benefit at longer $\Delta$. This suggests that the loss helps stabilize latent evolution by keeping direct and multi-hop predictions more consistent.

\noindent\textbf{Ablation study.}
\tabref{tab:ablation} compares six variants by the component they examine.
% 
% \textbf{(\#1/\#2/\#3)} 
Removing long-term consolidation while keeping the remaining architecture unchanged (\#1) causes the largest NLL degradation (8.26\%), while RMSE and CRPS also worsen. This supports explicit long-term history management alongside state evolution. We further shuffle the writing gates $g_i$ (\#2) and forgetting gates $a_i$ (\#3) to break their alignment with surprise and elapsed time $\Delta$, respectively. Shuffled writing causes the largest RMSE degradation (25.90\%) and performs worse than removing long-term consolidation on this metric, highlighting the importance of aligning writes with surprise. Shuffled forgetting also worsens all three metrics relative to the full model, supporting time-aware decay in the forgetting gates.
% 
% \textbf{(\#4)} 
We further observe that removing long-term consolidation (\#1) causes greater degradation in NLL and RMSE, whereas removing short-term buffers (\#4) causes greater degradation in CRPS (9.69\% \textit{vs.} 5.50\%).
This suggests that short-term buffers help the predictive distribution better match observations.
% 
% \textbf{(\#5/\#6)} 
% Both the photometric-only variant (\#5) and the variant without static context (\#6) perform worse than the full model across all three metrics, supporting the contributions of image inputs and static context.
Photometry remains the primary input, and removing either the image inputs (\#5) or the static context (\#6) leads to consistently lower performance across all three metrics, suggesting that these inputs serve as complementary evidence on top of photometry.

\begin{table}[t!]
\centering
\caption{\textbf{Ablation study} (\secref{sec4:pretraining}).
Red values mean the percentage increase in each metric relative to the last row (full model).
}
\label{tab:ablation}
\scriptsize
\renewcommand{\arraystretch}{1.45}
\renewcommand{\tabcolsep}{0.63mm}
\vspace{-3pt}
\begin{tabular}{r|lll}
\hline
Variant (No.) & NLL $\downarrow$ & RMSE $\downarrow$ & CRPS $\downarrow$ \\
\hline
\textit{w/o} long-term consolidation (\#1)
& 3.80 {\tiny\textcolor{red}{-8.26\%}}
& 128.07 {\tiny\textcolor{red}{-11.67\%}}
& 12.09 {\tiny\textcolor{red}{-5.50\%}} \\
shuffled gates $g_i$ in writing policy (\#2)
& 3.59 {\tiny\textcolor{red}{-2.28\%}}
& 144.39 {\tiny\textcolor{red}{-25.90\%}}
& 13.24 {\tiny\textcolor{red}{-15.53\%}} \\
shuffled gates $a_i$ in forgetting policy (\#3)
& 3.58 {\tiny\textcolor{red}{-1.99\%}}
& 125.81 {\tiny\textcolor{red}{-9.70\%}}
& 12.17 {\tiny\textcolor{red}{-6.20\%}} \\
\textit{w/o} short-term buffering (\#4)
& 3.64 {\tiny\textcolor{red}{-3.70\%}}
& 124.89 {\tiny\textcolor{red}{-8.89\%}}
& 12.57 {\tiny\textcolor{red}{-9.69\%}} \\
\textit{w/o} transient images (\#5)
& 3.62 {\tiny\textcolor{red}{-3.13\%}}
& 129.99 {\tiny\textcolor{red}{-13.34\%}}
& 12.32 {\tiny\textcolor{red}{-7.50\%}} \\
\textit{w/o} static context (\#6)
& 3.54 {\tiny\textcolor{red}{-0.85\%}}
& 128.60 {\tiny\textcolor{red}{-12.13\%}}
& 11.96 {\tiny\textcolor{red}{-4.36\%}} \\
\hline
\rowcolor{blue!5}
\textbf{\ourmodel~(Ours)}
& \textbf{3.51} & \textbf{114.69} & \textbf{11.46} \\
\hline
\end{tabular}
\end{table}
%%%%%%%%%%%%%%%%%%%

%Time-to-Peak Prediction for Young SNe Ia
% 年轻 Ia 型超新星的极大光度前测时
% Pre-maximum Chronometry of Young Type Ia Supernovae
\subsection{Time-to-Peak Prediction} \label{sec4:downstream_1}

\noindent\textbf{Task setup.}
% % verison1
% This estimates the time remaining until maximum brightness in a specified photometric band. Here, we study this task on Type Ia supernovae using ZTF observations. Predicting their peak times helps astronomers schedule follow-up before maximum light \cite{sedgewick2025aas2rto}, when observations can constrain the explosion and the progenitor system \cite{burke2025early,muller2026ztf}. We mainly focus on young events within 20 days of first detection \cite{miller2020ztf}.
% \DJI{Please clarify how samples are constructed from ZTF: which dataset or catalogue is used, how Type Ia supernovae are selected, and how data-label are organized.}
% For each event, the world model rolls out future states from the available observations. These states, together with the target band, are used to predict a distribution over the number of days from the prediction time to the peak.
% 任务的意义 >>> 天文学定义 + 具体实现 >>> 数据组织
Predicting the peak time of a Type Ia supernova helps schedule follow-up before maximum light \cite{sedgewick2025aas2rto}, when observations constrain the explosion and progenitor system \cite{burke2025early,muller2026ztf}.
Given the available observations, {\ourmodel} uses predicted future states to estimate a distribution over the days remaining until peak in a specified band.
We select spectroscopically confirmed Type Ia supernovae from \cite{fremling2020zwicky} and obtain their reference peak times by fitting a Bazin function \cite{bazin2009core} to the complete ZTF light curves, keeping those within five days of the catalog peak date.

% 任务的意义 >>> 天文学定义 + 具体实现 >>> 数据组织
% \sout{Time-to-peak prediction asks, for a young Type Ia supernova, how many days remain until it reaches maximum light. A supernova is \emph{young} when no more than 20 days have passed since its first detection, roughly the time a Type Ia supernova takes to rise to its peak \cite{miller2020ztf}.
% Observations before maximum light constrain the explosion and the progenitor system \cite{burke2025early,muller2026ztf}, so the time of peak tells astronomers how soon follow-up must start \cite{sedgewick2025aas2rto}.
% The input includes the future states rolled out by the world model, together with the band in which the peak is asked. The output is a predictive distribution over the number of days from now until the peak.}

\noindent\textbf{Evaluation.}
As shown in \tabref{tab:down_task1}, we retrain three task-specific models \cite{kenworthy2021salt3,russeil2024rainbow,de2024superphot} that can be adapted to time-to-peak prediction. We further compare two variants of {\ourmodel} (photometry-only and multimodal) with four leading pretrained models \cite{cabrera2024atat,yalavarthi2026reliable,rehemtulla2024zwicky,shah2026leveraging} selected from \tabref{tab:stageI} under the same linear-probing protocol, freezing each base model and training only a task-specific prediction head.
We evaluate the full predictive distribution using CRPS, approximated from predictive quantiles \cite{bracher2021evaluating}. Both metrics are reported in days. To assess peak timing accuracy, we further report the mean absolute error (MAE) \cite{gneiting2011making} between the predictive median and the reference time to peak. 

% The mean absolute error (MAE) \cite{gneiting2011making} measures the average absolute difference between the predictive median and the reference time to peak. Lower MAE indicates more accurate peak timing.
% We also report CRPS, approximated from predictive quantiles \cite{bracher2021evaluating}, to evaluate the full distribution of possible peak times.
% We report two metrics, both in days and averaged over all pre-maximum queries.
% The mean absolute error (MAE) \cite{gneiting2011making} averages the absolute difference between the predictive median and the reference time to peak. Lower MAE indicates more accurate peak timing.
% The continuous ranked probability score (CRPS) \cite{gneiting2007strictly,bracher2021evaluating} evaluates the full predictive distribution by combining errors across its quantiles. Lower CRPS indicates better agreement between the predicted distribution and the reference peak times.

\noindent\textbf{Downstream results.}
% version 2
The photometry-only variant of {\ourmodel} outperforms all competing models in \tabref{tab:down_task1}, achieving a CRPS of 0.929 days and an MAE of 1.262 days. Adding visual inputs further reduces CRPS by 2.31\% and MAE by 1.86\%, yielding the lowest errors of 0.908 and 1.239 days. Our multimodal variant achieves a CRPS 8.59\% lower than that of ATAT \cite{cabrera2024atat}, the strongest linear-probing baseline, and an MAE 39.95\% lower than that of SALT3 \cite{kenworthy2021salt3}, the best task-specific competitor. 
% The left panel of \figref{fig:exp_234} shows the per-case CRPS distribution. The errors of {\ourmodel} concentrate at small values, and the mean of every baseline lies to the right of ours, suggesting that the improvement holds across cases rather than on a few easy events.
% version 1
% (0.986-0.908)/0.986=7.91%
% (1.734-1.239)/1.239=39.95%
% We achieve the lowest MAE (1.239 days) and CRPS (0.908 days). 
% Its CRPS is 7.9\% lower than that of ATAT, the strongest frozen baseline, and its MAE is 28.5\% lower than that of SALT3, the best task-specific baseline.
% These task-specific methods trail the strongest frozen models. DreamerV3 is the best image-based baseline, with an MAE of 1.714 days, but remains behind the strongest photometry-only baselines. {\ourmodel}, which also uses images, outperforms both groups.

%%%%%%%百分比版%%%%%%%%%%%%
\begin{table}[t!]
\centering
\caption{\textbf{Results on time-to-peak prediction} (\secref{sec4:downstream_1}).}
% Red values denote percentage difference in metrics relative to the last row.}
\label{tab:down_task1}
\scriptsize
\renewcommand{\arraystretch}{1.4}
\renewcommand{\tabcolsep}{1.7mm}
\vspace{-3pt}
\begin{tabular}{rr cc ll}
\hline
Model & Venue & Phm. & Vis. & CRPS $\downarrow$ & MAE $\downarrow$ \\
\hline
\multicolumn{6}{l}{\textit{(a) Task-specific retraining}} \\
SALT3 \cite{kenworthy2021salt3} & ApJ 21 & \checkmark &  & 1.282 {\tiny\textcolor{red}{-41.19\%}} & 1.734 {\tiny\textcolor{red}{-39.95\%}} \\
Rainbow \cite{russeil2024rainbow} & A\&A 24 & \checkmark &  & 1.771 {\tiny\textcolor{red}{-95.04\%}} & 2.353 {\tiny\textcolor{red}{-89.91\%}} \\
Superphot+ \cite{de2024superphot} & ApJ 24 & \checkmark &  & 3.315 {\tiny\textcolor{red}{-265.09\%}} & 3.768 {\tiny\textcolor{red}{-204.12\%}} \\
\hline
\multicolumn{6}{l}{\textit{(b) Linear probing}$^\dag$} \\
ATAT \cite{cabrera2024atat} & A\&A 24 & \checkmark &  & 0.986 {\tiny\textcolor{red}{-8.59\%}} & 1.281 {\tiny\textcolor{red}{-3.39\%}} \\
MOSES \cite{yalavarthi2026reliable} & ICLR 26 & \checkmark &  & 1.371 {\tiny\textcolor{red}{-50.99\%}} & 1.715 {\tiny\textcolor{red}{-38.42\%}} \\
BTSbot \cite{rehemtulla2024zwicky} & ApJ 24 & \checkmark & \checkmark & 1.529 {\tiny\textcolor{red}{-68.39\%}} & 1.941 {\tiny\textcolor{red}{-56.66\%}} \\
ORACLE-2O \cite{shah2026leveraging} & arXiv 26 & \checkmark & \checkmark & 1.536 {\tiny\textcolor{red}{-69.16\%}} & 1.938 {\tiny\textcolor{red}{-56.42\%}} \\
\hline
% \rowcolor{blue!5}
\multicolumn{2}{c}{\ourmodel~\textit{(photometry-only)}} & \textbf{\checkmark} & & 0.929 {\tiny\textcolor{red}{-2.31\%}} & 1.262 {\tiny\textcolor{red}{-1.86\%}} \\
\rowcolor{blue!5}
\multicolumn{2}{c}{\textbf{\ourmodel~\textit{(multimodal)}}} & \textbf{\checkmark} & \textbf{\checkmark} & \textbf{0.908} & \textbf{1.239} \\
\hline
\end{tabular}
\begin{tablenotes}
\item $^\dag$The appendix \secref{app:downstream} provides the full comparison across all three downstream tasks.
\end{tablenotes}
\end{table}
%%%%%%%%%%%%%%%%%%%%%

\subsection{Detectability Window Estimation}
\label{sec4:downstream_2}

\noindent\textbf{Task setup.}
% 任务的意义 >>> 天文学定义 + 具体实现 >>> 数据组织
Knowing how long a transient will remain detectable helps avoid missing fading targets and plan observing resources ahead of time \cite{sedgewick2025aas2rto}.
This task estimates how long a transient remains detectable before fading below the detection limit.
AI models read the predicted future states and observing conditions to output a survival curve, giving the probability that the window has not ended at each future horizon.
We construct window labels by comparing measured fluxes with the detection limit \cite{masci2019zwicky,masci2023new}. This comparison places the window end between the last detectable observation and the first subsequent non-detection.
% Notably, these labels are introduced only during downstream training, even though the pretraining and downstream samples partially overlap in observation time.
% \sout{. A comparison between the measured fluxes and the detection limit reveals that the window ends between the last detectable and first non-detectable observations.}

% 
% Detectability window estimation aims to determine how long a transient remains detectable before it fades below the detection limit, answering until when it can still be observed. 
% Since spectroscopic and multi-band follow-up is possible only while a transient is detectable, knowing this window in advance helps avoid missing fading targets and plan their limited observing resources ahead of time \cite{sedgewick2025aas2rto}.
% By reading the future state rolled out by the model together with the observing conditions, the model outputs a survival curve, \ie the probability that the transient is still detectable at each future horizon, from which the remaining length of the window is estimated.
% \blue{For the downstream tasks, we additionally use ZTF forced photometry data from the IPAC service \cite{masci2023new} and ZTF exposure records from IRSA \cite{masci2019zwicky}. The exposure records identify the nights on which each transient position was observed.}

\noindent\textbf{Evaluation.}
In \tabref{tab:down_task2}, we compare both variants of {\ourmodel} against five task-specific models \cite{wu2023neural,bleistein2024dynamical,lee2024toward,sheng2026learning,yanagisawastrictly} and four pretrained models \cite{cabrera2024atat,yalavarthi2026reliable,rehemtulla2024zwicky,shah2026leveraging} under the same linear-probing protocol as described in \secref{sec4:downstream_1}.
We use NLL to assess how well the predicted distribution of window duration fits the observed windows.
We also report the integrated Brier score (IBS) \cite{graf1999assessment}, which averages squared errors between predicted detectability probabilities and observed binary outcomes across cases and future times where detectability status is known. Both metrics are dimensionless, as they represent normalized probabilities.
% \DJI{metric units? days or mag?}
% 这个先不说了
% Notably, although the pretraining and downstream samples come from partially overlapping periods, detectability-window labels are used exclusively for downstream adaptation. This prevents direct leakage of downstream labels into the pretrained model.

% \sout{The integrated Brier score (IBS) \cite{graf1999assessment} averages the squared differences between predicted detectability probabilities and observed binary outcomes (detectable or not), across cases with known outcomes and over future times. Lower IBS indicates more accurate detectability probabilities throughout the prediction period.
% We also report mean NLL to assess how well the predicted distribution of window duration explains the observed windows.}

% We report two metrics.
% NLL averages the negative log probability assigned to window durations consistent with the observations. Lower NLL indicates that the predicted duration distribution better explains the observed windows.
% The integrated Brier score (IBS) \cite{graf1999assessment} averages the squared differences between predicted detectability probabilities and observed binary outcomes (detectable or not). Lower IBS indicates more accurate detectability probabilities throughout the prediction period.

% stageI 用了23年的数据做val，所以解释一下标签没泄露。
\noindent\textbf{Downstream results.}
Our multimodal variant reduces NLL from 0.242 to 0.237 (2.11\%) and IBS from 0.023 to 0.020 (15.00\%) relative to the photometry-only one. 
Both variants outperform the competing baselines.
Against the strongest baseline for each metric, {\ourmodel} (multimodal) lowers NLL by 16.88\% compared with ICALD \cite{sheng2026learning} and IBS by 65.00\% compared with cenreg \cite{yanagisawastrictly}. 
\begin{table}[t!]
\centering
\caption{\textbf{Results of detectability window prediction} (\secref{sec4:downstream_2}).}
\label{tab:down_task2}
\scriptsize
\renewcommand{\arraystretch}{1.2}
\renewcommand{\tabcolsep}{1.5mm}
\vspace{-3pt}
  \begin{tabular}{rrccll}
  \hline
  Model & Venue & Phm. & Vis. & NLL $\downarrow$ & IBS $\downarrow$ \\
  \hline
  \multicolumn{6}{l}{\textit{(a) Task-specific retraining}} \\
  NFM-PF \cite{wu2023neural} & NeurIPS 23 & \checkmark &  & 0.360 {\tiny\textcolor{red}{-51.90\%}} & 0.059 {\tiny\textcolor{red}{-195.00\%}} \\
  CoxSig \cite{bleistein2024dynamical} & ICML 24 & \checkmark &  & 0.563 {\tiny\textcolor{red}{-137.55\%}} & 0.115 {\tiny\textcolor{red}{-475.00\%}} \\
  ConSurv \cite{lee2024toward} & NeurIPS 24 & \checkmark &  & 0.313 {\tiny\textcolor{red}{-32.07\%}} & 0.036 {\tiny\textcolor{red}{-80.00\%}} \\
  ICALD \cite{sheng2026learning} & ICLR 26 & \checkmark &  & 0.277 {\tiny\textcolor{red}{-16.88\%}} & 0.036 {\tiny\textcolor{red}{-80.00\%}} \\
  cenreg \cite{yanagisawastrictly} & ICML 26 & \checkmark &  & 0.376 {\tiny\textcolor{red}{-58.65\%}} & 0.033 {\tiny\textcolor{red}{-65.00\%}} \\
  \hline
  \multicolumn{6}{l}{\textit{(b) Linear probing}} \\
  ATAT \cite{cabrera2024atat} & A\&A 24 & \checkmark &  & 0.312 {\tiny\textcolor{red}{-31.65\%}} & 0.034 {\tiny\textcolor{red}{-70.00\%}} \\
  MOSES \cite{yalavarthi2026reliable} & ICLR 26 & \checkmark &  & 0.329 {\tiny\textcolor{red}{-38.82\%}} & 0.040 {\tiny\textcolor{red}{-100.00\%}} \\
  BTSbot \cite{rehemtulla2024zwicky} & ApJ 24 & \checkmark & \checkmark & 0.844 {\tiny\textcolor{red}{-256.12\%}} & 0.044
  {\tiny\textcolor{red}{-120.00\%}} \\
  ORACLE-2O \cite{shah2026leveraging} & arXiv 26 & \checkmark & \checkmark & 0.324 {\tiny\textcolor{red}{-36.71\%}} & 0.038
  {\tiny\textcolor{red}{-90.00\%}} \\
  \hline
  % \rowcolor{blue!5}
  \multicolumn{2}{c}{\ourmodel~(\textit{photometry-only})} & \textbf{\checkmark} & & 0.242 \tiny\textcolor{red}{-2.11\%} & 0.023 \tiny\textcolor{red}{-15.00\%} \\
  \rowcolor{blue!5}
  \multicolumn{2}{c}{\textbf{\ourmodel~(\textit{multimodal})}}  &\textbf{\checkmark} & \textbf{\checkmark} & \textbf{0.237} &
  \textbf{0.020} \\
  \hline
  \end{tabular}
\end{table}
%%%%%%%%%%%%%%%%%%%

\subsection{Color Evolution Forecasting}
\label{sec4:downstream_3}

\noindent\textbf{Task setup.}
% 任务的意义 >>> 天文学定义 + 具体实现 >>> 数据组织
The ($g-r$) color is the difference between a transient's magnitudes in the \(g\) and \(r\) photometric bands. It reflects the temperature of the emitting material and thus reveals the thermal evolution and the physical phase of a transient \cite{irani2024early}.
% Given a query time, {\ourmodel} rolls its state forward to that time and outputs a Gaussian distribution over the transient's $g-r$ color.
Given the observations available so far and a future query time, the task is to predict a probability distribution over the transient's ($g-r$) color at that time.
Color labels are constructed from ZTF public alerts \cite{patterson2019zwicky}, using $g$-band
and $r$-band difference fluxes measured for the same transient on the same day.
% Given a transient's observation history and a query night ahead, we predict a Gaussian distribution over its $g-r$ color. Targets are constructed from same-night detections in both bands. Color probes the evolving spectral shape \cite{russeil2024rainbow}, so this task provides clues to the transient's thermal evolution and evolutionary phase.

\noindent\textbf{Evaluation.}
We report the results on three task-specific models \cite{russeil2024rainbow,yalavarthi2024probabilistic,you2026latent} and four pretrained models \cite{cabrera2024atat,yalavarthi2026reliable,rehemtulla2024zwicky,shah2026leveraging}.
We use CRPS for the predictive color distribution and MAE for the predictive mean.
Both metrics are reported in magnitudes (mag), a logarithmic measure of brightness.

\noindent\textbf{Downstream results.}
Our two variants outperform all baselines in \tabref{tab:down_task3}, with only 0.001 mag separating them on each metric.
% This small gap may suggest that multiband photometry already captures much of the information relevant to color forecasting, leaving limited extra benefit from visual information.
This small gap is consistent with the view that color forecasting is largely a light-curve extrapolation problem, for which multiband photometry already carries most of the necessary information, leaving limited room for visual inputs to help.
The multimodal variant reduces CRPS by 12.96\% (0.014 mag) and MAE by 12.67\% (0.019 mag) relative to ATAT \cite{cabrera2024atat}.
\begin{table}[t!]
\centering
\caption{\textbf{Results of color evolution forecasting} (\secref{sec4:downstream_3}).}
% Groupings and notation follow \tabref{tab:task1}.}
\label{tab:down_task3}
\scriptsize
\renewcommand{\arraystretch}{1.4}
\renewcommand{\tabcolsep}{1.7mm}
\vspace{-3pt}
\begin{tabular}{rrccll}
\hline
Model & Venue & Phm. & Vis. & CRPS $\downarrow$ & MAE $\downarrow$ \\
\hline
\multicolumn{6}{l}{\textit{(a) Task-specific retraining}} \\
Rainbow \cite{russeil2024rainbow} & A\&A 24 & \checkmark &  & 0.327 {\tiny\textcolor{red}{-202.78\%}} & 0.428 {\tiny\textcolor{red}{-185.33\%}} \\
ProFITi \cite{yalavarthi2024probabilistic} & AAAI 25 & \checkmark &  & 0.150 {\tiny\textcolor{red}{-38.89\%}} & 0.195 {\tiny\textcolor{red}{-30.00\%}} \\
LLapDiff \cite{you2026latent} & ICML 26 & \checkmark &  & 0.317 {\tiny\textcolor{red}{-193.52\%}} & 0.348 {\tiny\textcolor{red}{-132.00\%}} \\
\hline
\multicolumn{6}{l}{\textit{(b) Linear probing}} \\
ATAT \cite{cabrera2024atat} & A\&A 24 & \checkmark &  & 0.122 {\tiny\textcolor{red}{-12.96\%}} & 0.169 {\tiny\textcolor{red}{-12.67\%}} \\
MOSES \cite{yalavarthi2026reliable} & ICLR 26 & \checkmark &  & 0.180 {\tiny\textcolor{red}{-66.67\%}} & 0.237 {\tiny\textcolor{red}{-58.00\%}} \\
BTSbot \cite{rehemtulla2024zwicky} & ApJ 24 & \checkmark & \checkmark & 0.203 {\tiny\textcolor{red}{-87.96\%}} & 0.228 {\tiny\textcolor{red}{-52.00\%}} \\
ORACLE-2O \cite{shah2026leveraging} & arXiv 26 & \checkmark & \checkmark & 0.271 {\tiny\textcolor{red}{-150.93\%}} & 0.288 {\tiny\textcolor{red}{-92.00\%}} \\
\hline
% \rowcolor{blue!5}
\multicolumn{2}{c}{\ourmodel~\textit{(photometry-only)}} & \textbf{\checkmark} & & 0.109 {\tiny\textcolor{red}{-0.93\%}} & 0.151 {\tiny\textcolor{red}{-0.67\%}} \\
\rowcolor{blue!5}
\multicolumn{2}{c}{\textbf{\ourmodel~\textit{(multimodal)}}} &\textbf{\checkmark} & \textbf{\checkmark} & \textbf{0.108} & \textbf{0.150} \\
\hline
\end{tabular}
\end{table}
%%%%%%%%%%%%%%%%%%%
\section{Conclusion}

% We proposed {\ourmodel} to learn transient evolution directly in latent space through a recursive update--predict loop. This loop combines conditioning on elapsed time and observing configuration, memory reconfiguration at long-short timescales, and explicit self-consistency regularization on latent dynamics. Experiments on four transient forecasting benchmarks show that {\ourmodel} outperforms the baselines. These results demonstrate the value of latent world modeling for accurate and consistent forecasting of bright transients in astronomical survey data.

% We presented {\ourmodel}, a world modeling framework for astronomical transient forecasting built around a recursive update--predict loop. Experiments across four forecasting tasks show improvements over the compared baselines. Our ablations show that how observations are incorporated and retained affects subsequent forecasts, while explicit self-consistency regularization improves both predictive likelihood and agreement between direct and composed predictions. These findings suggest that sustaining the loop benefits from selective use of accumulated evidence together with consistent latent evolution, supporting accurate forecasting of bright transients from survey observations.
% 保守版本
We presented {\ourmodel}, a world modeling framework for astronomical transient forecasting built around a recursive update--predict loop. Experiments across four forecasting tasks show encouraging results compared with the evaluated baselines. Our ablations suggest that how observations are incorporated and retained matters for subsequent forecasts, while explicit self-consistency regularization can improve predictive likelihood and agreement between direct and composed predictions. These findings support the potential of combining selective memory updates with latent regularization to sustain recursive forecasting of bright transients from survey observations.

\noindent\textbf{Outlooks.}
% Our model focuses on viewpoint-conditioned observation transitions and assumes the underlying celestial scene to be quasi-static over the modeled horizon. Modeling its intrinsic evolution across cosmic time would require additional temporal or simulation-based supervision beyond the scope of the current data.
We see two promising directions.
\textbf{(a)} Beyond ZTF transients.
The formulation is not limited to one survey: pass-band and limiting depth enter as observing conditions, so the same model can in principle read LSST data \cite{ivezic2019lsst} if pass-bands are encoded by wavelength rather than as categoris.
The benchmark contains only bright, spectroscopically classified transients. 
Extending it to fainter, unclassified alerts and to stochastic variables such as active galactic nuclei \cite{fagin2024latent} would test how far a pretrained model transfers, and would demand better encoding \cite{li2026discrete} and alignment \cite{li2026multimodal} of heterogeneous data.
% Extending it to fainter alerts without spectroscopic classifications and to stochastic variables such as active galactic nuclei \cite{fagin2024latent} would test how far a pretrained world model transfers. 
% Meanwhile, these extensions would require {\ourmodel} to accommodate more diverse observing conditions and data modalities, placing greater demands on how heterogeneous observations are encoded \cite{li2026discrete} and aligned \cite{li2026multimodal}.
\textbf{(b)} World modeling of simulations.
Numerical simulations \cite{he2026gpu} offer what observations cannot: full states of a system under controlled interventions.
A world model can then act as a learned integrator for the most expensive sub-processes.
In star-by-star galaxy simulations, hot, fast-moving supernova ejecta force very short time steps; a deep-learning surrogate for the supernova shell expansion \cite{hirashima2023spatiotemporal} cuts the cost by about 75\% while reproducing the star formation history \cite{hirashima2025asura}.  
% forecast the expansion of supernova shells with deep learning  and use such a surrogate inside galaxy simulations, which reduces the computational cost by about 75\% while reproducing the star formation history \cite{hirashima2025asura}.
% The update-predict loop of {\ourmodel} matches this kind of task: the state is updated from the simulated gas around the explosion, and the transition jumps directly to the end of a longer global time step instead of integrating many short ones.
The update-predict loop of {\ourmodel} fits this task: the state is updated from the simulated gas around the explosion, and the transition replaces many short integration steps with one longer global step.
% optionally, remove the next line to save space
% Similar surrogates are emerging for $N$-body dynamics \cite{he2019learning,breen2020newton} and for astrochemical networks, whose stiff equations dominate the cost of hydro-chemical simulations.
% Large astrophysical simulation suites conducted by modern performance-portable codes \cite{he2026qedvineutralhydrogen,Shen2026} can supply the training data, and a world model pretrained on simulations and adapted to observations could connect the two.

% \newpage
% \noindent\textbf{LLM usage statement.} We used Claude to assist with editing author-produced text, data processing, and figures, with the authors retaining full responsibility for the manuscript and results.
{
    \small
    \bibliographystyle{ieeenat_fullname}
    \bibliography{main}
}

% \clearpage
% \setcounter{page}{1}
\maketitlesupplementary
\appendix

\section{Guarantees for the Self-consistency}
\label{app:guarantees}

This section states what the two self-consistency regularization of \secref{sec:state_dynamics} guarantee. Proposition~\ref{prop:exact} shows that a zero consistency gap in multi-hop invariance (\equref{eq:cons}) makes the dynamics $q_\phi$ an exact one-parameter semigroup, i.e., the solution operator of an autonomous ODE on the latent state. Proposition~\ref{prop:bound} shows how a small gap bounds the forecast error at long horizons in terms of the error at short ones. Corollary~\ref{cor:transfer} shows that, once the dynamics are a semigroup, an exact next-hop match (\equref{eq:prior_loss}) carries over to every later alert of the same sequence.

\paragraph{Settings.}
Throughout, $\Phi_\Delta:=q_\phi(\cdot,\Delta)$ denotes the learned transition at horizon $\Delta$, so that $\Phi_\Delta\mathbf s$ is the state reached from $\mathbf s$ by one hop of $\Delta$ days, and $\Phi_b\Phi_a\mathbf s$ the state reached by a hop of $a$ days followed by a hop of $b$ days. $\Delta_{\max}=30$\,d is the largest training horizon. $S\subset\mathbb R^d$ is a set of states that is \emph{closed} under the transitions, i.e., $\mathbf s\in S$ implies $\Phi_\Delta\mathbf s\in S$ for every $\Delta\le\Delta_{\max}$ (for instance, all observation-updated states together with all their rollouts). Closedness matters because a multi-hop route passes through intermediate states, and the hypotheses must apply at those states as well. For a split ratio $\rho\in(0,1)$ we define the worst-case consistency gap between the one-hop and the two-hop route,
\begin{equation}
  \varepsilon_\rho(\Delta):=\sup_{\mathbf s\in S}\big\lVert\Phi_\Delta\mathbf s-\Phi_{(1-\rho)\Delta}\Phi_{\rho\Delta}\mathbf s\big\rVert_2 ,
  \label{eq:gap}
\end{equation}
which is the square root of \equref{eq:cons} (the residual of the multi-hop loss) for a fixed $\rho$, maximised over states. In words, $\varepsilon_\rho(\Delta)=0$ means that, for every state, hopping $\Delta$ at once and hopping $\rho\Delta$ then $(1-\rho)\Delta$ give exactly the same state. \figref{fig:loss_ablation} (right) reports the same gap at $\rho=\tfrac12$ averaged over test states; $\varepsilon_{1/2}$ is its worst case.

\begin{proposition}[exactness]
\label{prop:exact}
Assume $\Phi_0=\mathrm{id}$, that $(\mathbf s,\Delta)\mapsto\Phi_\Delta(\mathbf s)$ is continuous, and that $\varepsilon_\rho(\Delta)=0$ for all $\Delta\in(0,\Delta_{\max}]$ and all $\rho\in[0.2,0.8]$. Then $\Phi_{a+b}=\Phi_b\circ\Phi_a$ on $S$ for all $a,b\ge0$ with $a+b\le\Delta_{\max}$. If moreover $\Phi$ is $C^1$ and $\mathbf v(\mathbf s):=\partial_\Delta\Phi_\Delta(\mathbf s)\big|_{\Delta=0}$ is locally Lipschitz, then $\Phi_\Delta(\mathbf s)$ is the solution at time $\Delta$ of $\dot{\mathbf s}=\mathbf v(\mathbf s)$ started at $\mathbf s$.
\end{proposition}

\begin{proof}
The hypothesis only says that two-hop routes with a split ratio in $[0.2,0.8]$ agree with the one-hop route. We have to show that \emph{every} split, including very unbalanced ones such as $1$\,d followed by $29$\,d, agrees as well. The proof builds this up in three steps: equal hops, rational splits, all splits; a fourth step derives the ODE.

\emph{Step 1: $n$ equal hops equal one long hop.} Fix a hop length $h>0$ and an integer $n\ge1$ with $nh\le\Delta_{\max}$. We claim that
\begin{equation}
  \Phi_{nh}\mathbf s=\underbrace{\Phi_h\circ\Phi_h\circ\dots\circ\Phi_h}_{n\text{ times}}\,\mathbf s=:\Phi_h^{\circ n}\mathbf s\qquad\text{for all }\mathbf s\in S .
  \label{eq:equal-hops}
\end{equation}
For $n=1$ there is nothing to show. For $n=2$, apply the hypothesis with $\Delta=2h$ and $\rho=\tfrac12$: the one-hop route $\Phi_{2h}\mathbf s$ equals the two-hop route $\Phi_h\Phi_h\mathbf s$. For $n=3$, apply the hypothesis with $\Delta=3h$ and $\rho=\tfrac13$ (which lies in $[0.2,0.8]$): $\Phi_{3h}\mathbf s=\Phi_{2h}(\Phi_h\mathbf s)$. The intermediate state $\Phi_h\mathbf s$ lies in $S$ by closedness, so the case $n=2$ applies to it and gives $\Phi_{2h}(\Phi_h\mathbf s)=\Phi_h\Phi_h\Phi_h\mathbf s$. The general case is the same argument by strong induction: for $n\ge2$ let $m=\lfloor n/2\rfloor$, so that $m\ge1$, $n-m\ge1$, and $m/n\in[\tfrac13,\tfrac12]\subset[0.2,0.8]$ (for even $n$ the ratio is exactly $\tfrac12$; for odd $n\ge3$ it is $\tfrac{n-1}{2n}\in[\tfrac13,\tfrac12)$). The hypothesis with $\Delta=nh$ and $\rho=m/n$ gives
\begin{equation}
  \Phi_{nh}\mathbf s=\Phi_{(n-m)h}\big(\Phi_{mh}\mathbf s\big).
  \label{eq:split-step}
\end{equation}
Both $m$ and $n-m$ are smaller than $n$, so by the induction hypothesis $\Phi_{mh}=\Phi_h^{\circ m}$ on $S$ and $\Phi_{(n-m)h}=\Phi_h^{\circ(n-m)}$ on $S$; the second identity is applied at the state $\Phi_{mh}\mathbf s$, which lies in $S$ by closedness. Substituting both into \equref{eq:split-step} concatenates $m$ and then $n-m$ hops of length $h$, which is \equref{eq:equal-hops}.

\emph{Step 2: rational splits.} Let $\Delta\le\Delta_{\max}$ and let the split point be a rational fraction of the horizon: $a=\tfrac pq\Delta$ and $b=\Delta-a=\tfrac{q-p}{q}\Delta$ for integers $0<p<q$. Put $h=\Delta/q$, so that $a=ph$, $b=(q-p)h$ and $\Delta=qh$, and all three multiples are at most $\Delta_{\max}$. Step 1 applied three times gives, for every $\mathbf s\in S$,
\begin{equation}
  \Phi_b\big(\Phi_a\mathbf s\big)=\Phi_h^{\circ(q-p)}\big(\Phi_h^{\circ p}\mathbf s\big)=\Phi_h^{\circ q}\mathbf s=\Phi_\Delta\mathbf s .
\end{equation}
Note that nothing restricts $p/q$ here: the ratio may be $\tfrac1{30}$ or $\tfrac{29}{30}$. The restricted range $[0.2,0.8]$ was needed only in Step 1, and there only through the balanced ratios $m/n$.

\emph{Step 3: all splits.} Fix $\mathbf s\in S$ and $\Delta\le\Delta_{\max}$, and consider the two-hop route as a function of the second hop,
\begin{equation}
  F(b):=\Phi_b\big(\Phi_{\Delta-b}\mathbf s\big),\qquad b\in[0,\Delta].
\end{equation}
Because $q_\phi$ is a neural network with continuous activations and a continuous encoding of $\Delta$, $\Phi_\Delta(\mathbf s)$ is jointly continuous in $(\mathbf s,\Delta)$, hence $F$ is continuous in $b$. By Step 2, $F(b)=\Phi_\Delta\mathbf s$ whenever $b/\Delta$ is rational, and the rationals are dense in $[0,1]$. A continuous function that equals a constant on a dense set equals that constant everywhere, so $F(b)=\Phi_\Delta\mathbf s$ for every $b\in[0,\Delta]$; the endpoints $b=0$ and $b=\Delta$ also follow from $\Phi_0=\mathrm{id}$. Writing $a=\Delta-b$, this is $\Phi_{a+b}=\Phi_b\circ\Phi_a$ on $S$ for all $a,b\ge0$ with $a+b\le\Delta_{\max}$, which proves the first claim.

\emph{Step 4: from the semigroup law to an ODE.} Let $\mathbf v(\mathbf s)=\partial_\Delta\Phi_\Delta(\mathbf s)|_{\Delta=0}$ be the velocity of the state at the start of a rollout. For a residual parameterisation $q_\phi(\mathbf s,\Delta)=\mathbf s+g(\Delta)\,f(\mathbf s,\Delta)$ with a time gate satisfying $g(0)=0$, as in our implementation of \equref{eq:transition}, this velocity is $g'(0)\,f(\mathbf s,0)$. Fix $\mathbf s\in S$ and consider the curve $\mathbf y(\Delta):=\Phi_\Delta\mathbf s$. For $\Delta+h\le\Delta_{\max}$ the semigroup law gives $\mathbf y(\Delta+h)=\Phi_h\big(\mathbf y(\Delta)\big)$; differentiating with respect to $h$ at $h=0$, the left-hand side gives $\dot{\mathbf y}(\Delta)$ and the right-hand side gives $\mathbf v\big(\mathbf y(\Delta)\big)$ by the definition of $\mathbf v$ at the point $\mathbf y(\Delta)$. Hence $\dot{\mathbf y}=\mathbf v(\mathbf y)$ with $\mathbf y(0)=\Phi_0\mathbf s=\mathbf s$: the rollout curve solves the ODE. If $\mathbf v$ is locally Lipschitz, the Picard--Lindel\"of theorem states that this initial-value problem has exactly one solution, so the rollout curve is that solution. In other words, $q_\phi$ returns in a single hop what a numerical integrator of $\dot{\mathbf s}=\mathbf v(\mathbf s)$ would return after many small steps.
\end{proof}

\begin{figure*}[t]
\centering
\includegraphics[width=\linewidth]{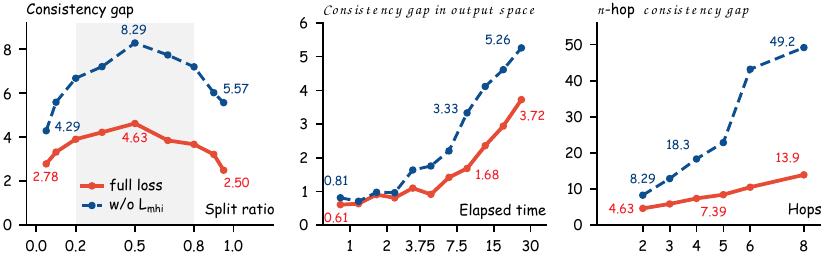}
\vspace{-7pt}
\caption{\textbf{Effect of multi-hop invariance on the learned dynamics.}
[Left] Consistency gap against the split ratio $\rho$ at an elapsed time of 30 days; the shaded band is the range sampled in training.
[Center] Consistency gap in output space. Between the fluxes predicted by the direct forecast and the two-hop forecast (nMgy), against the elapsed time.
[Right] $n$-hop consistency gap. Between one direct hop and $n$ equal hops over 30 days, against the number of hops.}
\label{fig:app_dyn}
\end{figure*}

\begin{remark}
Only the balanced ratios $m/n\in[\tfrac13,\tfrac12]$ enter the proof, so the sampled range $U(0.2,0.8)$ in \equref{eq:cons} is more than sufficient for the guarantee. Empirically, the model trained with this range attains a lower consistency gap at every split ratio from 0.05 to 0.95 (\figref{fig:app_dyn}, left).
\end{remark}

\begin{proposition}[error propagation]
\label{prop:bound}
Let $\Phi^\star$ be the ideal transition, which satisfies the semigroup law, let $S$ also be closed under $\Phi^\star_{\Delta/2^{k}}$ for $k=1,\dots,K$, let $e(h):=\sup_{\mathbf s\in S}\lVert\Phi_h\mathbf s-\Phi^\star_h\mathbf s\rVert_2$ be the worst-case error of a hop of length $h$, let $\varepsilon:=\varepsilon_{1/2}$ be the worst-case consistency gap at the midpoint split, and let every half hop $\Phi_{\Delta/2^{k}}$, $k=1,\dots,K$, be $L$-Lipschitz on $S$, i.e., $\lVert\Phi_{h}\mathbf x-\Phi_{h}\mathbf y\rVert\le L\lVert\mathbf x-\mathbf y\rVert$ for all $\mathbf x,\mathbf y\in S$ and $h=\Delta/2^{k}$ (the first inequality below needs only $k=1$). Then
\begin{equation}
\begin{aligned}
  e(\Delta)&\le\varepsilon(\Delta)+(1+L)\,e(\Delta/2),\\
  e(\Delta)&\le\sum_{k=0}^{K-1}(1+L)^k\,\varepsilon\big(\Delta/2^k\big)+(1+L)^K e\big(\Delta/2^K\big).
\end{aligned}
\label{eq:bound}
\end{equation}
\end{proposition}

\begin{proof}
Write $Q:=\Phi_{\Delta/2}$ for the learned half hop and $Q^\star:=\Phi^\star_{\Delta/2}$ for the ideal half hop. Because the ideal transition satisfies the semigroup law, the ideal long hop is two ideal half hops, $\Phi^\star_\Delta=Q^\star Q^\star$. Fix $\mathbf s\in S$. We compare the learned long hop $\Phi_\Delta\mathbf s$ with the ideal long hop $Q^\star Q^\star\mathbf s$ by passing through two intermediate routes, first two learned half hops, then an ideal half hop followed by a learned one:
\begin{align*}
\Phi_\Delta\mathbf s-Q^\star Q^\star\mathbf s
&=\big(\Phi_\Delta\mathbf s-QQ\mathbf s\big)\\
&\quad+\big(QQ\mathbf s-QQ^\star\mathbf s\big)\\
&\quad+\big(QQ^\star\mathbf s-Q^\star Q^\star\mathbf s\big).
\end{align*}
We bound the three differences separately. The first compares one learned hop with two learned half hops: this is exactly the consistency gap that \equref{eq:cons} penalises, so its norm is at most $\varepsilon(\Delta)$. The second applies the \emph{same} learned half hop $Q$ to two different inputs, $Q\mathbf s$ and $Q^\star\mathbf s$, which differ by the error of one learned half hop, at most $e(\Delta/2)$; the Lipschitz property says that $Q$ can amplify this input difference by at most the factor $L$, so the norm of the second difference is at most $L\,e(\Delta/2)$. The third applies the learned and the ideal half hop to the \emph{same} input $Q^\star\mathbf s$, which lies in $S$ by closedness, so its norm is at most $e(\Delta/2)$. By the triangle inequality,
\begin{equation}
  \lVert\Phi_\Delta\mathbf s-\Phi^\star_\Delta\mathbf s\rVert\le\varepsilon(\Delta)+L\,e(\Delta/2)+e(\Delta/2),
\end{equation}
and taking the supremum over $\mathbf s\in S$ gives the first inequality in \equref{eq:bound}.

For the second inequality, apply the first one to the horizon $\Delta/2$ in place of $\Delta$, which gives $e(\Delta/2)\le\varepsilon(\Delta/2)+(1+L)\,e(\Delta/4)$, and substitute:
\begin{equation*}
  e(\Delta)\le\varepsilon(\Delta)+(1+L)\,\varepsilon(\Delta/2)+(1+L)^2\,e(\Delta/4).
\end{equation*}
Repeating the substitution for $e(\Delta/4)$, $e(\Delta/8),\dots$ a total of $K$ times yields the sum in \equref{eq:bound}.
\end{proof}

\noindent\textit{Reading the bound.} The right-hand side separates two kinds of quantities. $e(\Delta/2^K)$ is the error of a short hop; for $\Delta=30$\,d and $K=3$ this is the error at $3.75$\,d, a horizon supervised by the flux supervision and $\mathcal{L}_{\mathrm{nhp}}$ (\equref{eq:prior_loss}). The $\varepsilon(\Delta/2^k)$ are the consistency gaps at $30$, $15$ and $7.5$\,d, which are what $\mathcal{L}_{\mathrm{mhi}}$ drives down; \figref{fig:loss_ablation} reports their average over held-out states. The bound therefore decomposes the long-horizon error into the consistency gaps along the halving chain and the error of a short, densely supervised hop, and it tightens as either decreases.

\paragraph{Structure versus content.}
Propositions~\ref{prop:exact} and \ref{prop:bound} concern the structure of the dynamics: multi-hop invariance restricts $q_\phi$ to the family of self-consistent dynamics, and this family is large: every one-parameter semigroup has zero consistency gap. Which member of the family is learned is decided by the supervised losses: $\mathcal{L}_{\mathrm{nhp}}$ (\equref{eq:prior_loss}) in latent space and the flux supervision in observation space. The next result shows how the two combine: under the semigroup law, a match at the gaps between consecutive alerts carries over to every later alert.

\begin{corollary}[next-hop fidelity transfers along the alert sequence]
\label{cor:transfer}
Let $\mathbf s_i,\dots,\mathbf s_j$ be the observation-updated states at alert times $t_i<\dots<t_j$, with gaps $\Delta_k=t_{k+1}-t_k$, total horizon $D=t_j-t_i\le\Delta_{\max}$ and $n=j-i$ hops. If multi-hop invariance is exact (the hypothesis of Proposition~\ref{prop:exact}) and next-hop prediction is exact along the sequence, $\Phi_{\Delta_k}\mathbf s_k=\mathbf s_{k+1}$ for $k=i,\dots,j-1$, then the direct hop reaches the observation-updated state $n$ alerts later: $\Phi_D\mathbf s_i=\mathbf s_j$.
\end{corollary}

\begin{proof}
Applying the semigroup law of Proposition~\ref{prop:exact} repeatedly, the direct hop equals the chain of hops along the actual gaps, $\Phi_D=\Phi_{\Delta_{j-1}}\circ\dots\circ\Phi_{\Delta_i}$ on $S$. Evaluating the chain at $\mathbf s_i$ and using next-hop exactness one hop at a time, $\Phi_{\Delta_i}\mathbf s_i=\mathbf s_{i+1}$, then $\Phi_{\Delta_{i+1}}\mathbf s_{i+1}=\mathbf s_{i+2}$, and so on, gives $\Phi_D\mathbf s_i=\mathbf s_j$.
\end{proof}

The corollary is the mechanism behind the sentence in \secref{sec:state_dynamics} of the main paper: $\mathcal{L}_{\mathrm{nhp}}$ only ever supervises the hop to the next alert, yet together with $\mathcal{L}_{\mathrm{mhi}}$ it pins the direct forecast at every later alert, a horizon that receives no direct supervision in latent space. The flux supervision then ties those states to the measured fluxes.

\paragraph{Summary.}
Multi-hop invariance fixes the structure of the latent dynamics (Proposition~\ref{prop:exact}) and controls how forecast errors grow with the horizon (Proposition~\ref{prop:bound}); next-hop prediction fixes their content at the gaps between consecutive alerts, which the semigroup law extends to later alerts (Corollary~\ref{cor:transfer}); and the flux supervision ties the resulting states to measurements. Each of the three contributes a different part, and each statement above says precisely what the other two add.

\section{Analyses of the Multi-hop Regularization}
\label{app:dynamics}

We further analyze how multi-hop invariance ($\mathcal{L}_{\mathrm{mhi}}$) shapes the learned dynamics. \figref{fig:loss_ablation} of the main paper compares a direct forecast with two equal hops in latent space. Going beyond this setting, we ask whether the consistency still holds when the interval is split unequally, whether it carries over from latent space to output space, and whether it extends to more than two hops. \figref{fig:app_dyn} answers each question on the test set, comparing the full objective with the variant trained without $\mathcal{L}_{\mathrm{mhi}}$ under the same recipe.

\noindent\textbf{Split ratio $\rho$.}  Multi-hop invariance (\equref{eq:cons}) compares a direct forecast over an elapsed time $\Delta$ with two successive forecasts over $\rho\cdot\Delta$ and $(1-\rho)\cdot\Delta$. The split ratio $\rho\in(0,1)$ sets where the interval is divided, \eg, $\rho=0.2$ divides 30 days into 6 and 24 days, and is drawn from $\mathcal{U}(0.2,0.8)$ in training. 
% \figref{fig:loss_ablation} (left panel) reports the consistency gap at the midpoint split, $\rho=\tfrac12$; here we additionally report it for $\rho$ from 0.05 to 0.95 at $\Delta=30$ days. The same trend holds at every split ratio: the full objective stays below the variant without $\mathcal{L}_{\mathrm{mhi}}$, within and beyond the sampled range (shaded band). Sampling this range is thus sufficient for consistency over all splits.
As shown in the left panel of \figref{fig:app_dyn}, the full model (red) has a lower gap than the variant without $\mathcal{L}_{\mathrm{mhi}}$ (blue) at every $\rho$, roughly $1.5\times$ to $2.2\times$ lower. The advantage holds both inside the sampled range (shaded band) and outside it: 2.50 versus 5.57 at $\rho=0.95$. The gap of both models peaks near $\rho=\tfrac12$ and shrinks toward the two ends.
% , where one of the two hops becomes short and the composition is closer to a single direct hop. 
% Sampling $\rho$ only in $[0.2,0.8]$ is therefore sufficient: the learned consistency generalizes to unseen split ratios.

% \noindent\textbf{Multi-hop consistency over prediction space.} We further assess the multi-hop consistency in output space: we decode the one-hop state and the two-hop state ($\rho=\tfrac12$) with the same readout, under the conditions of a later observation, and take the absolute difference between the two predicted fluxes in nMgy. As shown in the middle panel of \figref{fig:app_dyn}, the same trend holds in output space: the full objective stays below the variant without $\mathcal{L}_{\mathrm{mhi}}$, and the margin widens with the elapsed time. The consistency learned in latent space therefore also holds for the predicted flux.

\noindent\textbf{Multi-hop consistency in output space.}
Beyond the latent space, we ask whether this consistency survives decoding into the observable output. We decode the one-hop state and the two-hop state ($\rho=\tfrac12$) with the same readout at the same later observation time, and measure the absolute difference between the two predicted fluxes (in nMgy). Here, a smaller value means the two forecasts agree better. As shown in the middle panel of \figref{fig:app_dyn}, our full model (red) keeps this difference small across all elapsed times, whereas the variant without $\mathcal{L}_{\mathrm{mhi}}$ (blue) drifts apart from it as the elapsed time grows. At 30 days, the difference is 3.72 nMgy for the full model versus 5.26 nMgy without $\mathcal{L}_{\mathrm{mhi}}$, and the gap between the two widens steadily with elapsed time. This indicates that the consistency enforced by $\mathcal{L}_{\mathrm{mhi}}$ in the latent dynamics is not lost at the readout stage. The decoded flux is also stable over multiple prediction hops, so predicting directly or through an intermediate step yields close to the same light curve.

% \noindent\textbf{Multi-hop consistency over latent space.} We further test more than two hops: the 30-day interval is divided into $n$ equal hops, the setting of \equref{eq:equal-hops}, and the state reached is compared with a single direct hop. As shown in the right panel of \figref{fig:app_dyn}, the full objective stays below the variant without $\mathcal{L}_{\mathrm{mhi}}$ at every number of hops, and the margin widens with the number of hops. Multi-hop invariance thus remains effective beyond two hops.

\noindent\textbf{Multi-hop consistency in latent space.}
We lastly test whether the consistency extends beyond two hops. We divide the 30-day interval into $n$ equal hops, following the setting of \equref{eq:equal-hops}, roll the latent state forward through all $n$ hops, and measure its gap to the state reached by a single direct 30-day hop; a smaller gap means the rollout agrees better with the direct prediction. As shown in the right panel of \figref{fig:app_dyn}, the gap of the full model (red) grows only slowly with the number of hops, from 4.63 at $n{=}2$ to 13.9 at $n{=}8$. Without $\mathcal{L}_{\mathrm{mhi}}$ (blue), the gap is larger at every $n$ and grows much faster, from 8.29 to 49.2, about $3.5\times$ that of the full model at $n{=}8$. This suggests that without $\mathcal{L}_{\mathrm{mhi}}$, the inconsistency accumulates along the chain of hops, and $\mathcal{L}_{\mathrm{mhi}}$ suppresses this accumulation to some extent. Although the loss only constrains two-hop composition, multi-hop invariance remains effective well beyond two hops, so an $n$-step rollout stays close to the direct prediction.

\begin{figure}[t!]
\centering
\includegraphics[width=\linewidth]{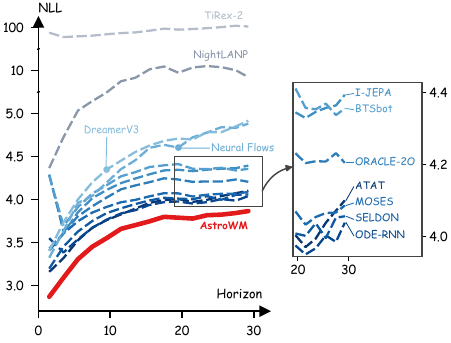}
\vspace{-15pt}
\caption{\textbf{The NLL scores of future-flux prediction over various forecast horizons.}}
\label{fig:exp_1}
\end{figure}

\section{Additional Results}
\label{app:downstream}

We further verify the forecast quality at various horizons, and the downstream results of all pretrained models.

\noindent\textbf{NLL \textit{vs.} forecast horizon.} \tabref{tab:stageI} reports average NLL over all forecast horizons. We evaluate every model at each forecast horizon, \ie, the gap between the last available observation and the queried time, from 0 to 30 days in two-day bins. The results on all competing models are shown in \figref{fig:exp_1}. {\ourmodel} (red line) attains the lowest NLL at every horizon, which indicates that its advantage holds from short-term to month-long forecasts.

\noindent\textbf{Downstream tasks.} Beyond the baselines shown in the main paper, we attach the same task head to every pretrained model of \tabref{tab:stageI} and train it under the same linear probing protocol on each downstream task. The results are listed in Tables~\ref{tab:app_task1}--\ref{tab:app_task3}. All settings and metrics follow the setups described in the main paper.

\begin{table}[t!]
\centering
\scriptsize
\renewcommand{\arraystretch}{1.19}
\renewcommand{\tabcolsep}{1.3mm}
\caption{\textbf{Time-to-peak prediction.}}
\label{tab:app_task1}
\vspace{-8pt}
\begin{tabular}{rrccll}
\hline
Model & Venue & Phm. & Vis. & CRPS $\downarrow$ & MAE $\downarrow$ \\
\hline
\multicolumn{6}{l}{\textit{(a) Task-specific retraining}} \\
SALT3 \cite{kenworthy2021salt3} & ApJ 21 & \checkmark &  & 1.282 & 1.734 \\
Rainbow \cite{russeil2024rainbow} & A\&A 24 & \checkmark &  & 1.771 & 2.353 \\
Superphot+ \cite{de2024superphot} & ApJ 24 & \checkmark &  & 3.315 & 3.768 \\
\hline
\multicolumn{6}{l}{\textit{(b) Linear probing}} \\
ODE-RNN \cite{rubanova2019latent} & NeurIPS 19 & \checkmark &  & 1.046 & 1.363 \\
Neural Flows \cite{bilovs2021neural} & NeurIPS 21 & \checkmark &  & 1.174 & 1.550 \\
ATAT \cite{cabrera2024atat} & A\&A 24 & \checkmark &  & 0.986 & 1.281 \\
SELDON \cite{wu2026seldon} & AAAI 26 & \checkmark &  & 1.203 & 1.619 \\
MOSES \cite{yalavarthi2026reliable} & ICLR 26 & \checkmark &  & 1.371 & 1.715 \\
TiRex-2 \cite{podest2026tirex} & NeurIPS 26 & \checkmark &  & 1.680 & 2.218 \\
NightLANP \cite{chaini2026probabilistic} & arXiv 26 & \checkmark &  & 1.441 & 1.978 \\
I-JEPA \cite{assran2023self} & CVPR 23 & \checkmark & \checkmark & 1.853 & 2.338 \\
BTSbot \cite{rehemtulla2024zwicky} & ApJ 24 & \checkmark & \checkmark & 1.529 & 1.941 \\
DreamerV3 \cite{hafner2025mastering} & Nature 25 & \checkmark & \checkmark & 1.371 & 1.714 \\
ORACLE-2O \cite{shah2026leveraging} & arXiv 26 & \checkmark & \checkmark & 1.536 & 1.938 \\
\hline
\multicolumn{2}{c}{\ourmodel~\textit{(photometry-only)}} & \checkmark &  & 0.929 & 1.262 \\
\rowcolor{blue!5}
\multicolumn{2}{c}{\textbf{\ourmodel~\textit{(multimodal)}}} & \checkmark & \checkmark & \textbf{0.908} & \textbf{1.239} \\
\hline
\end{tabular}
\end{table}

\begin{table}[t!]
\centering
\scriptsize
\renewcommand{\arraystretch}{1.18}
\renewcommand{\tabcolsep}{1.3mm}
\vspace{-2pt}
\caption{\textbf{Detectability window estimation.}}
\label{tab:app_task2}
\vspace{-10pt}
\begin{tabular}{rrccll}
\hline
Model & Venue & Phm. & Vis. & NLL $\downarrow$ & IBS $\downarrow$ \\
\hline
\multicolumn{6}{l}{\textit{(a) Task-specific retraining}} \\
NFM-PF \cite{wu2023neural} & NeurIPS 23 & \checkmark &  & 0.360 & 0.059 \\
CoxSig \cite{bleistein2024dynamical} & ICML 24 & \checkmark &  & 0.563 & 0.115 \\
ConSurv \cite{lee2024toward} & NeurIPS 24 & \checkmark &  & 0.313 & 0.036 \\
ICALD \cite{sheng2026learning} & ICLR 26 & \checkmark &  & 0.277 & 0.036 \\
cenreg \cite{yanagisawastrictly} & ICML 26 & \checkmark &  & 0.376 & 0.033 \\
\hline
\multicolumn{6}{l}{\textit{(b) Linear probing}} \\
ODE-RNN \cite{rubanova2019latent} & NeurIPS 19 & \checkmark &  & 0.238 & 0.020 \\
Neural Flows \cite{bilovs2021neural} & NeurIPS 21 & \checkmark &  & 0.265 & 0.031 \\
ATAT \cite{cabrera2024atat} & A\&A 24 & \checkmark &  & 0.312 & 0.034 \\
SELDON \cite{wu2026seldon} & AAAI 26 & \checkmark &  & 0.278 & 0.029 \\
MOSES \cite{yalavarthi2026reliable} & ICLR 26 & \checkmark &  & 0.329 & 0.040 \\
TiRex-2 \cite{podest2026tirex} & NeurIPS 26 & \checkmark &  & 0.454 & 0.071 \\
NightLANP \cite{chaini2026probabilistic} & arXiv 26 & \checkmark &  & 0.368 & 0.058 \\
I-JEPA \cite{assran2023self} & CVPR 23 & \checkmark & \checkmark & 0.492 & 0.080 \\
BTSbot \cite{rehemtulla2024zwicky} & ApJ 24 & \checkmark & \checkmark & 0.844 & 0.044 \\
DreamerV3 \cite{hafner2025mastering} & Nature 25 & \checkmark & \checkmark & 0.862 & 0.072 \\
ORACLE-2O \cite{shah2026leveraging} & arXiv 26 & \checkmark & \checkmark & 0.324 & 0.038 \\
\hline
\multicolumn{2}{c}{\ourmodel~\textit{(photometry-only)}} & \checkmark &  & 0.242 & 0.023 \\
\rowcolor{blue!5}
\multicolumn{2}{c}{\textbf{\ourmodel~\textit{(multimodal)}}} & \checkmark & \checkmark & \textbf{0.237} & \textbf{0.020} \\
\hline
\end{tabular}
\end{table}

\begin{table}[t!]
\centering
\scriptsize
\renewcommand{\arraystretch}{1.19}
\renewcommand{\tabcolsep}{1.3mm}
\vspace{-2pt}
\caption{\textbf{Color evolution forecasting.}}
\label{tab:app_task3}
\vspace{-10pt}
\begin{tabular}{rrccll}
\hline
Model & Venue & Phm. & Vis. & CRPS $\downarrow$ & MAE $\downarrow$ \\
\hline
\multicolumn{6}{l}{\textit{(a) Task-specific retraining}} \\
Rainbow \cite{russeil2024rainbow} & A\&A 24 & \checkmark &  & 0.327 & 0.428 \\
ProFITi \cite{yalavarthi2024probabilistic} & AAAI 25 & \checkmark &  & 0.150 & 0.195 \\
LLapDiff \cite{you2026latent} & ICML 26 & \checkmark &  & 0.317 & 0.348 \\
\hline
\multicolumn{6}{l}{\textit{(b) Linear probing}} \\
ODE-RNN \cite{rubanova2019latent} & NeurIPS 19 & \checkmark &  & 0.121 & 0.169 \\
Neural Flows \cite{bilovs2021neural} & NeurIPS 21 & \checkmark &  & 0.124 & 0.175 \\
ATAT \cite{cabrera2024atat} & A\&A 24 & \checkmark &  & 0.122 & 0.169 \\
SELDON \cite{wu2026seldon} & AAAI 26 & \checkmark &  & 0.124 & 0.175 \\
MOSES \cite{yalavarthi2026reliable} & ICLR 26 & \checkmark &  & 0.180 & 0.237 \\
TiRex-2 \cite{podest2026tirex} & NeurIPS 26 & \checkmark &  & 0.175 & 0.233 \\
NightLANP \cite{chaini2026probabilistic} & arXiv 26 & \checkmark &  & 0.161 & 0.228 \\
I-JEPA \cite{assran2023self} & CVPR 23 & \checkmark & \checkmark & 0.164 & 0.228 \\
BTSbot \cite{rehemtulla2024zwicky} & ApJ 24 & \checkmark & \checkmark & 0.203 & 0.228 \\
DreamerV3 \cite{hafner2025mastering} & Nature 25 & \checkmark & \checkmark & 0.205 & 0.287 \\
ORACLE-2O \cite{shah2026leveraging} & arXiv 26 & \checkmark & \checkmark & 0.271 & 0.288 \\
\hline
\multicolumn{2}{c}{\ourmodel~\textit{(photometry-only)}} & \checkmark &  & 0.109 & 0.151 \\
\rowcolor{blue!5}
\multicolumn{2}{c}{\textbf{\ourmodel~\textit{(multimodal)}}} & \checkmark & \checkmark & \textbf{0.108} & \textbf{0.150} \\
\hline
\end{tabular}
\end{table}
% X_suppl_ref 是附录的参考文献单独列出来的，如果需要附录和正文分开的话，可以单独编译附录的参考文献
% \input{CVPR2027/sec/X_suppl_refs}
% \input{CVPR2027/sec/X_rebuttal_material}

\end{document}